\documentclass[10pt,journal,epsfig,twoside]{IEEEtran}
\usepackage{amsmath,amsfonts}
\usepackage{algorithm}
\usepackage{algpseudocode}

\usepackage{subeqnarray}
\usepackage{array}
\usepackage[caption=false,font=normalsize,labelfont=sf,textfont=sf]{subfig}
\usepackage{tabularx}      
\usepackage{textcomp}
\usepackage{stfloats}
\usepackage{url}
\usepackage{verbatim}
\usepackage{graphicx}
\usepackage{cite}
\usepackage{bm}
\usepackage{dsfont}
\usepackage{pifont}
\usepackage{amssymb}
\usepackage{caption} 
\usepackage{comment} 
\usepackage{makecell}  
\usepackage{xcolor} 
\usepackage{colortbl} 
\usepackage{booktabs} 
\usepackage{cellspace}  
\usepackage{multirow}
\usepackage{diagbox}
\newcommand{\RNum}[1]{\uppercase\expandafter{\romannumeral #1\relax}}	
\renewcommand{\baselinestretch}{0.98}

\begin{document}
\IEEEoverridecommandlockouts

\title{Movable Antennas in FDD MIMO Systems: PMI Codebook Design Toward 3GPP Standardization}
 \author{Boyu Ning,~\IEEEmembership{Member,~IEEE}, Changhao Liu,~\IEEEmembership{Student Member,~IEEE}, Zheng Lin,~\IEEEmembership{Member,~IEEE}, \\ Weidong Mei,~\IEEEmembership{Member,~IEEE}, and Emil Bj{\"o}rnson,~\IEEEmembership{Fellow,~IEEE}

\thanks{Boyu Ning and Emil Bj{\"o}rnson are with the Department of Communication Systems, KTH Royal Institute of Technology, 100 44 Stockholm, Sweden (emails: boydning@outlook.com and emilbjo@kth.se). }  

\thanks{ Changhao Liu and Weidong Mei are with National Key Laboratory of Wireless Communications, University of Electronic Science and Technology of China, Chengdu 611731, China (emails: lch3001@163.com and wmei@uestc.edu.cn).}

\thanks{ Zheng Lin is with the Interdisciplinary Centre for Security, Reliability and Trust, University of Luxembourg, Luxembourg (e-mail: zhenglin@ieee.org).}

}
\maketitle

\begin{abstract}
Downlink beamforming in frequency-division duplexing systems relies on precoding matrix indicator (PMI) feedback, but the standardized codebooks are tailored to fixed-position antenna (FPA) arrays and cannot be directly reused when antennas become movable. This paper investigates PMI-based beamforming for movable antenna (MA) systems by extending the legacy Type II codebook into a design that may be integrated into future versions of the Third Generation Partnership Project standard. We first propose a dual-polarized planar quad-position MA architecture to enhance the spatial degrees of freedom of beamforming while enabling low-overhead indication. We then show that the legacy codebook's beam bases and angle sampling are no longer valid for MA systems, and propose a corresponding correction. Since an MA-oriented PMI codebook also needs to indicate the antenna positions, we further propose three standard-compliant indication schemes, each offering a distinct trade-off between positioning flexibility and feedback overhead. Based on the proposed codebook, the user equipment needs to compute the PMI parameters by solving an achievable rate maximization problem. To this end, we use dual-polarization simultaneous orthogonal matching pursuit together with objective simplification and equivalent-channel reformulation to separately determine the beam support, antenna positions, and combination coefficients. Unlike high-complexity joint optimization, our method is more practical and substantially outperforms FPA-based benchmarks.
\end{abstract}

\section{Introduction}
Multi-antenna transmission has been a driving force behind the capacity growth of wireless networks for more than three decades. The early studies by Winters and Foschini established that spatial diversity and spatial multiplexing can be harvested when multiple antennas are deployed at one or both ends of a link~\cite{Winters1987a,Foschini1996a}. This line of research eventually matured into the massive multiple-input multiple-output (MIMO) paradigm, which has become a hallmark of fifth-generation (5G) New Radio (NR) deployments~\cite{Marzetta2010TDD,emilten}. By steering energy toward intended receivers and simultaneously serving multiple data streams, beamforming provides a substantial boost in spectral efficiency and link reliability~\cite{rappaportmmWavebook,prasad2017energy}. As research moves toward sixth-generation, the trend is toward even larger apertures, including gigantic MIMO in the upper mid-band~\cite{GiganticMIMO}, millimeter-wave massive MIMO~\cite{busari2017millimeter}, and terahertz ultra-massive MIMO~\cite{ningmimo}.

The benefits of beamforming are contingent upon the availability of channel state information (CSI) at the transmitter. In time-division duplexing (TDD) mode, reciprocity allows the downlink channel to be inferred from uplink sounding signals~\cite{Marzetta2010TDD}. In frequency-division duplexing (FDD) mode, however, reciprocity is absent, and the user equipment (UE) must estimate the downlink channel from reference signals and return the precoding matrix to the base station (BS)~\cite{38.211}. Sending the precoding matrix by element-wise quantization is impractical because it consumes excessive uplink resources. To address this, the Third Generation Partnership Project (3GPP) introduced the precoding matrix indicator (PMI) framework, in which a codebook is known to both the BS and the UE~\cite{38.214}. In 5G NR, the Type II codebooks allow the precoding matrix to be reconstructed from a limited set of parameters, such as beam indices, amplitude coefficients, and phase coefficients~\cite{ning2026precoding}. The UE reports only these parameters, which the BS uses to reconstruct the precoding matrix for downlink transmission. In the FDD systems considered here, this feedback provides the BS with the precoding information it needs for downlink beamforming.

Recently, movable antenna (MA) technology has been recognized as a promising way to exploit channel spatial variations~\cite{ma2024mimo,ningMA,zhu2025a,shao20256d}. Note that a fixed-position antenna (FPA) array with half-wavelength spacing that fills the entire aperture attains the performance upper bound, which no MA system can surpass. MA is instead motivated by the practical assumption that filling the entire aperture with antenna elements is unaffordable. With a limited number of elements that must be moved within a designated region, MA systems create additional degrees of freedom that can be exploited to enhance received signal power, suppress interference, and improve spatial multiplexing, thereby outperforming FPA arrays in such scenarios. These advantages have stimulated a large body of work on MA position optimization, ranging from transmit-power minimization~\cite{zhu2024movable} to multi-beamforming~\cite{ma2024multi}, hybrid beamforming~\cite{zhang2025movable}, wide-beam coverage~\cite{wang2025movable}, physical-layer security~\cite{mei2024secure}, and near-field~\cite{ding2025near, zhu2025movable} or wideband scenarios~\cite{irshad2025optimizing, zhu2024performance}. Nevertheless, the overwhelming majority of existing MA studies assume that the transmitter has access to instantaneous or statistical CSI and jointly optimize antenna positions and precoding, without accounting for the limited-feedback constraint imposed by practical 3GPP protocols. Recently, a few works have relaxed this assumption by accounting for imperfect~\cite{zhao2026movable} or partial CSI~\cite{zeng2025csi, zhang2026a, lu2026deep}. However, the studies discussed above generally rely on TDD systems, while a substantial share of practical cellular networks use FDD spectrum. In FDD systems, both the antenna-position indication and the precoding matrix should be conveyed for MA systems, whereas the legacy codebook is built for FPA arrays with uniform spacing. This necessitates a new codebook that jointly encodes precoding and antenna positioning while remaining compatible with the legacy 3GPP Type II codebook.

Motivated by the above, this paper develops an MA-oriented codebook that can be integrated into future versions of the 3GPP standard. We first propose a dual-polarized planar quad-position movable antenna (DP-QPMA) architecture. Then, we develop a new PMI codebook design for MA systems, and finally present a method for the UE to compute the codebook parameters. The main contributions are summarized as follows.

\begin{itemize}
\item We present a downlink transmission procedure for MA-based FDD MIMO systems and propose a DP-QPMA architecture, where each dual-polarized MA pair can be placed at one of four discrete positions within a local square region. Unlike the legacy 3GPP protocol that reports only beam selection and combination coefficients for fixed-position arrays, the DP-QPMA architecture introduces an additional antenna position indicator, thereby enlarging the spatial degrees of freedom of beamforming while enabling low-overhead indication.

\item We develop a new MA-oriented PMI codebook that jointly encodes precoding and antenna positioning. We introduce a binary equivalent position matrix to describe the discrete antenna layout and derive a virtual-angle sampling rule tailored to non-uniform element spacing. Based on these, we propose new MA beam bases that explicitly incorporate the antenna position parameters and jointly represent the coupled horizontal and vertical phase responses. To indicate the MA positions, three feedback options (i.e., bitmap, Cartesian, and partial selection) are proposed, each offering a distinct trade-off between positioning flexibility and feedback overhead.

\item We devise a three-stage procedure for computing the PMI parameters. The first stage identifies the beam support via a proposed dual-polarization simultaneous orthogonal matching pursuit (DP-SOMP) algorithm, which is tailored to the dual-polarized beam selection problem. With the support fixed, the second stage refines the antenna positions by maximizing developed objectives that approximate the original achievable rate but are cheaper to evaluate. In the final stage, the combination coefficients are optimized over the equivalent low-dimensional channel, which facilitates the direct use of the classical singular value decomposition (SVD) algorithm.

\end{itemize}

This paper is organized as follows. Sec.~\ref{sec_model} presents the system model and the DP-QPMA architecture. Sec.~\ref{sec_codebook} develops the MA-oriented PMI codebook and the antenna position indication schemes. Sec.~\ref{sec_IV} formulates the parameter computation problem and proposes the three-stage solution. Sec.~\ref{sec_num} provides numerical results, and Sec.~\ref{sec_conclude} concludes the paper.

 \begin{figure}[t]
\centering
\includegraphics[width=3.3in]{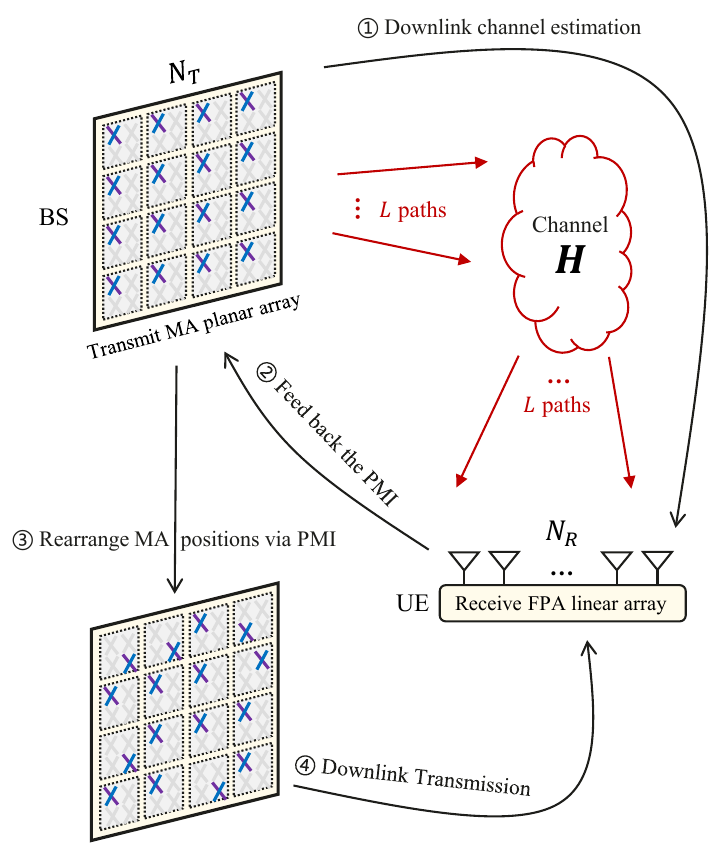}
\caption{An MA-based FDD MIMO system with downlink channel estimation, PMI feedback, MA rearrangement, and downlink transmission.}\label{framework}
\vspace{-8pt}
\end{figure}

\section{System Model}\label{sec_model}
As shown in Fig.~\ref{framework}, we consider a single-user MA-based FDD MIMO system, where a BS equipped with \(N_T\) movable transmit antennas communicates with a UE equipped with \(N_R\) fixed receive antennas, arranged as \(N_R/2\) dual-polarized pairs. Due to the absence of channel reciprocity in FDD systems, the UE is required to perform downlink channel estimation based on downlink reference signals transmitted by the BS. Subsequently, the UE computes the desired MA positions and precoding matrices intended for downlink data transmission and implicitly reports them to the BS. 

In conventional non-MA systems, the 3GPP standard has established a low-overhead feedback mechanism, referred to as the PMI codebook, which enables the precoding matrix to be characterized by a small set of parameters. Specifically, after estimating the channel matrix, the UE computes the corresponding parameters using the legacy PMI codebook and feeds them back to the BS. In contrast, MA systems introduce an additional spatial degree of freedom through reconfigurable antenna positions. As a result, the UE estimates the channel field response instead of the matrix-form channel, which necessitates a new PMI codebook design that jointly accounts for precoding and antenna positioning while respecting the legacy 3GPP constraints.

\subsection{DP-QPMA Array}

 \begin{figure}[t]
\centering
\includegraphics[width=3.3in]{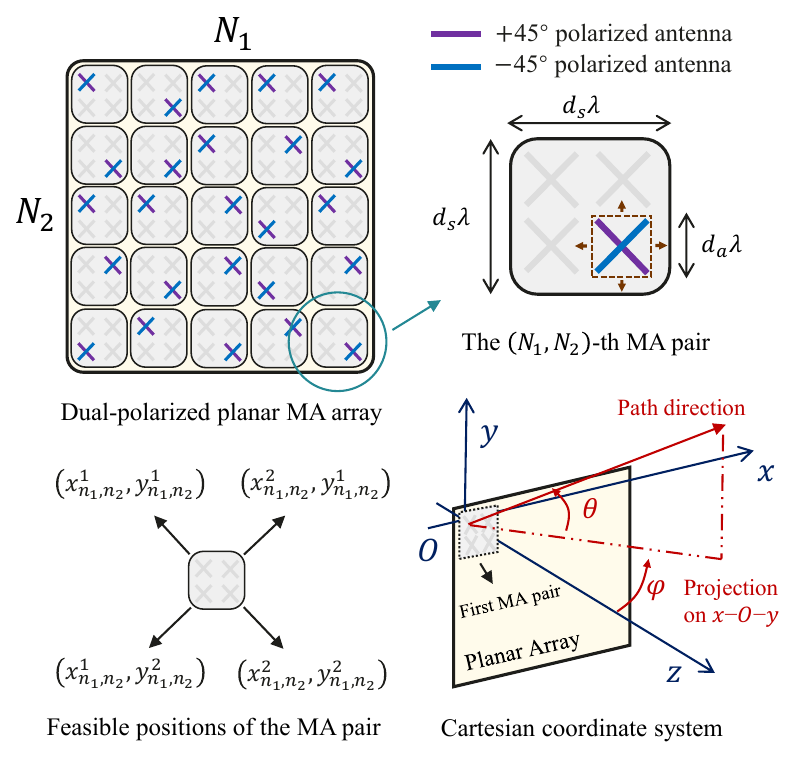}
\caption{Illustration of the DP-QPMA array, feasible positions of the dual-polarized MA pairs, and the path direction in the Cartesian coordinate system.}\label{array}
\vspace{-12pt}
\end{figure}

We consider a DP-QPMA array consisting of $N_T = 2N_1 N_2$ antennas, which are grouped into $N_1 N_2$ dual-polarized MA pairs, where $N_1$ and $N_2$ denote the numbers of such pairs along the horizontal and vertical directions, respectively. A three-dimensional Cartesian coordinate system $xyz$ is established to describe the positions of the MA pairs, as illustrated in Fig.~\ref{array}. The coordinate of the $(n_1,n_2)$-th transmit MA pair is denoted by $\mathbf{p}_{n_1,n_2} = [x_{n_1,n_2}, y_{n_1,n_2}]^T$, whose position can be mechanically or electrically adjusted within the local $x$-$O$-$y$ plane. We collect all position vectors into the following matrix
\begin{equation}
        {\bf{P}}=[\mathbf{p}_{1,1},...,\mathbf{p}_{N_1,1},...,\mathbf{p}_{N_1,N_2}]\in \mathbb{R}^{2\times N_1N_2}.
\end{equation}

Let $\lambda$ denote the carrier wavelength. For each dual-polarized MA pair, the aperture size of each dual-polarized antenna element is assumed to be a square of side length $d_a\lambda$, and each pair is allowed to be placed at only four possible positions. Accordingly, the feasible position set of the $(n_1,n_2)$-th transmit MA pair is given by
\begin{equation}
 \mathcal{C}_{n_1,n_2} = \left\{ 
\left(x_{n_1,n_2}^{i}, y_{n_1,n_2}^{j}\right)\big|\;i,j\in \{1,2\} 
\right\}.   
\end{equation}

We index the dual-polarized MA pair at the upper-left corner of the array as $(1,1)$, and take the first feasible point of this pair as the coordinate origin, i.e., $(x_{1,1}^{1}, y_{1,1}^{1}) = (0,0)$. The feasible positions of each MA pair lie within a local square region of side length $d_s\lambda$, with $d_s \geq 2d_a$. Consequently, the feasible positions are specified as
\begin{equation}\label{realp}
\begin{aligned}
x_{n_1,n_2}^{1} &= d_s\lambda(n_1-1), 
&
y_{n_1,n_2}^{1} &= d_s\lambda(n_2-1), \\
x_{n_1,n_2}^{2} &= x_{n_1,n_2}^{1} + \frac{d_s\lambda}{2},
&
y_{n_1,n_2}^{2} &= y_{n_1,n_2}^{1} + \frac{d_s\lambda}{2},
\end{aligned}
\end{equation}
for $n_1 = 1,2,\dots, N_1$ and $n_2 = 1,2,\dots, N_2$.

Our considered transmit architecture only allows for limited discrete positions within the $x$-$O$-$y$ plane. This design choice is primarily motivated by practical system constraints and standardization considerations.\footnote{A continuous feasible region is ruled out by prohibitive optimization complexity and feedback overhead at the UE, and z-axis mobility would further enlarge the region and complicate hardware, while front-to-back mobility introduces inter-antenna blockage and diffraction interference.}

\subsection{Channel Field Response}
For MA systems, the channel response is determined by the propagation environment and the positions of the MAs. Therefore, unlike classical multipath channel models, which are characterized by multipath losses and path angles at both the transmitter and receiver sides, the channel field response matrix additionally introduces the antenna positions as model parameters. This matrix characterizes the channel state at arbitrary MA positions within a given field.

In the scenario considered in this work, as illustrated in Fig.~\ref{framework}, we assume that the propagation environment consists of $L$ paths, with a dual-polarized MA planar array deployed at the BS and a dual-polarized uniform linear array (ULA) of fixed-position antennas at the UE. Assuming ideal polarization isolation, the dual-polarized channel field response matrix has a block-diagonal structure, which can be written as
\begin{equation}\label{eq:channel_field_response}
\begin{aligned}
\mathbf{H}(\mathbf{P}) &=
\begin{bmatrix}
\mathbf{H}^{(1)}(\mathbf{P}) & \mathbf{0} \\
\mathbf{0} & \mathbf{H}^{(2)}(\mathbf{P})
\end{bmatrix} \\
&=
\begin{bmatrix}
\mathbf{A}_R \boldsymbol{\Sigma}^{(1)} \mathbf{A}_T^{H} & \mathbf{0} \\
\mathbf{0} & \mathbf{A}_R \boldsymbol{\Sigma}^{(2)} \mathbf{A}_T^{H}
\end{bmatrix},
\end{aligned}
\end{equation}
where for $p\in\{1,2\}$ we have
\begin{equation}
\mathbf{H}^{(p)}(\mathbf{P}) = \sqrt{\frac{1}{L}} \sum_{l=1}^{L} \mu_l^{(p)} \, \mathbf{a}_r(\psi_l) \, \mathbf{a}_t^{H}(\theta_l, \varphi_l,\mathbf{P}),
\end{equation}
and
\begin{align}
\mathbf{A}_R &\triangleq \left[ \mathbf{a}_r(\psi_1), \mathbf{a}_r(\psi_2), \ldots, \mathbf{a}_r(\psi_L) \right] \in \mathbb{C}^{(N_R/2) \times L}, \\
\mathbf{A}_T &\triangleq \left[ \mathbf{a}_t(\theta_1, \varphi_1,\mathbf{P}),  \ldots, \mathbf{a}_t(\theta_L, \varphi_L, \mathbf{P}) \right] \in \mathbb{C}^{N_1N_2 \times L}, \\
\boldsymbol{\Sigma}^{(p)} &\triangleq \sqrt{\frac{1}{L}} \, \mathrm{diag}\left( \mu_1^{(p)}, \mu_2^{(p)}, \ldots, \mu_L^{(p)} \right) \in \mathbb{C}^{L \times L}.
\end{align}

Here, $\mu_l^{(p)}$ denotes the complex path gain of the $l$-th path for the $p$-th polarization. The paths are sorted in descending order of their combined energy, i.e., $|\mu_1^{(1)}|^2 + |\mu_1^{(2)}|^2 \geq |\mu_2^{(1)}|^2 + |\mu_2^{(2)}|^2 \geq \cdots \geq |\mu_L^{(1)}|^2 + |\mu_L^{(2)}|^2$. Since ideal polarization isolation is assumed, the receive array response vector is identical for the two polarizations. The receive array response vector $\mathbf{a}_r(\psi_l) \in \mathbb{C}^{(N_R/2) \times 1}$ for the half-wavelength spaced ULA at the UE is 
\begin{equation}
\mathbf{a}_r(\psi_l) = \left[ 1, e^{j \pi \sin\psi_l},  \ldots, e^{j (N_R/2-1) \pi \sin\psi_l} \right]^{T},
\end{equation}
where $\psi_l$ is the path angle of arrival (AoA) of the $l$-th path. For the planar MA array at the BS, since ideal polarization isolation is assumed, the transmit array response vector is identical for the two polarizations. The transmit array response vector  
$\mathbf{a}_t(\theta_l, \varphi_l, \mathbf{P}) \in \mathbb{C}^{N_1N_2 \times 1}$ depends on the MA position matrix $\mathbf{P}$, and follows
\begin{equation}\label{tresp}
\begin{aligned}
\mathbf{a}_t(\theta_l, \varphi_l, \mathbf{P}) &=
\Big[
 e^{j \frac{2\pi}{\lambda} ( x_{1,1}\cos\theta_l\sin\varphi_l + y_{1,1} \sin\theta_l )},
  \ldots, \\
& \qquad  e^{j \frac{2\pi}{\lambda} ( x_{N_1,N_2}\cos\theta_l\sin\varphi_l + y_{N_1,N_2} \sin\theta_l )}
\Big]^{T},
\end{aligned}
\end{equation}
where $\theta_l$ and $\varphi_l$ are the elevation and azimuth path angles of departure (AoDs), respectively. The phase of each element in \eqref{tresp} is computed according to its projections onto the $x$- and $y$-axes in the Cartesian coordinate system shown in Fig.~\ref{array}.

\subsection{Feedback Procedure and Achievable Rate}
The BS sends pilot signals using a default configuration of the MA array in which it is set such that all MAs are located at the first position, i.e., 
\begin{equation}\label{default}
 x_{n_1,n_2}=x_{n_1,n_2}^{1},\;\; y_{n_1,n_2}=y_{n_1,n_2}^{1},\; \forall n_1,n_2.   
\end{equation}
Through downlink channel estimation, the UE can acquire the propagation parameters of the channel field response, i.e., the complex path gains, AoAs, and AoDs, by using traditional channel estimation methods~\cite{ma2020sparse}. Then, the UE uses a new PMI codebook (to be designed in the next section) to compress the downlink strategy information, i.e., the MA positions and the precoding matrix at the BS, for low-overhead feedback. An optimization problem (to be proposed in Sec.~\ref{sec_IV}) is solved to determine this information at the UE.

Upon receiving the PMI information, the BS rearranges the MA positions $\mathbf{P} \in \mathbb{R}^{2 \times N_1N_2}$ and reconstructs the precoding matrix \(\mathbf{W} \in \mathbb{C}^{N_T \times \nu}\) for downlink transmission. The received signal at the UE is given by
\begin{equation}\label{eq:data_transmission}
\mathbf{y} = \mathbf{H}(\mathbf{P}) \mathbf{W} \mathbf{x} + \mathbf{n},
\end{equation}
where \(\mathbf{x} \in \mathbb{C}^{\nu \times 1}\) is the transmitted data symbol vector, \(\nu\) is the number of layers, and \(\mathbf{n}\) is the additive white Gaussian noise. Using \(\mathcal{CN}\) to denote a circularly symmetric complex Gaussian distribution, we have \(\mathbf{x} \sim \mathcal{CN}(\mathbf{0}, \mathbf{I}_{\nu})\) and \(\mathbf{n} \sim \mathcal{CN}(\mathbf{0}, \sigma_n^2 \mathbf{I}_{N_R})\). The precoding matrix is subject to the total power constraint, i.e., \(\operatorname{Tr}\left(\mathbf{W}^{H}\mathbf{W}\right) \le P\), where \(P\) is the maximum transmit power. With the considered Gaussian signaling, the achievable rate in the MA-oriented FDD MIMO system is
\begin{equation}
\begin{aligned}
 R(\mathbf{W},\mathbf{P}) &\triangleq \log_2 \det\left( \mathbf{I}_{\nu} + \frac{1}{\sigma_n^2} \mathbf{W}^{H} \mathbf{H}^{H}(\mathbf{P}) \mathbf{H}(\mathbf{P}) \mathbf{W} \right).
\end{aligned}
\label{eq:mutual_info}
\end{equation}

To maximize the achievable rate, the optimization of the MA position matrix $\mathbf{P}$ and the precoding matrix $\mathbf{W}$ must be jointly considered. Nevertheless, obtaining the optimal solution at the BS is prohibitively difficult in practice. On the one hand, this is a combinatorial problem in discrete arrangement, and obtaining the optimal solution requires traversing all combinations, which incurs extremely high computational complexity. On the other hand, even though the optimal precoding matrix $\mathbf{W}^{\star}$ for a given MA configuration can be derived from the SVD of the channel matrix, this solution is not achievable in practical systems due to the limited feedback constraint imposed by 3GPP protocols.

\section{MA-based PMI Codebook Design}\label{sec_codebook}
In this section, we design a novel PMI codebook that conveys both the selected MA positions and the associated precoding information. We first introduce an equivalent position matrix that characterizes the antenna positions using binary elements. Then, we analyze the limitations of conventional codebook sampling schemes when applied to MA arrays and propose a new precoding matrix structure tailored for MA systems. Finally, we present three alternative options for indicating the equivalent position matrix, offering different trade-offs between positioning flexibility and feedback overhead.

\subsection{Equivalent Position Matrix}
For conventional codebooks, the UE is required to report a set of indices of the array response vectors, which serve as the spatial basis for constructing the precoding matrix. In MA systems, however, the array response vectors depend on the antenna positions and thus need to be calculated accordingly. To reduce the computational overhead and enable efficient indication, we propose an equivalent position matrix.

By substituting \eqref{realp} into \eqref{tresp}, the array response vector can be rewritten as
\begin{align}\label{maarray}
\mathbf{a}_t &=
\Big[
 e^{j \frac{2\pi}{\lambda} ( x_{1,1}\cos\theta_l\sin\varphi_l + y_{1,1} \sin\theta_l )},
  \ldots, \notag\\
& \qquad \qquad \qquad e^{j \frac{2\pi}{\lambda} ( x_{N_1,N_2}\cos\theta_l\sin\varphi_l + y_{N_1,N_2} \sin\theta_l )}
\Big]^{T},\notag\\
& = \Big[
  e^{j {\pi}d_s [  \hat x_{1,1}\cos\theta_l\sin\varphi_l + \hat y_{1,1} \sin\theta_l ]},
  \ldots, \\
& \quad e^{j {\pi}d_s [ (2n_1 -2 + \hat x_{n_1,n_2})\cos\theta_l\sin\varphi_l + (2n_2 -2 + \hat y_{n_1,n_2}) \sin\theta_l ]},  \notag\\
& \qquad \ldots, \notag\\
& \quad e^{j {\pi}d_s [ (2N_1 -2 + \hat x_{N_1,N_2})\cos\theta_l\sin\varphi_l + (2N_2 -2 + \hat y_{N_1,N_2}) \sin\theta_l ]}\Big]^{T}, \notag
\end{align}
where 
\begin{align}
\hat{x}_{n_1,n_2} &= 
\begin{cases}
0, & \text{if}\; x_{n_1,n_2}=x_{n_1,n_2}^{1}, \\
1, & \text{if}\; x_{n_1,n_2}=x_{n_1,n_2}^{2}
\end{cases}, \\
\hat{y}_{n_1,n_2} &= 
\begin{cases}
0, & \text{if}\; y_{n_1,n_2}=y_{n_1,n_2}^{1}, \\
1, & \text{if}\; y_{n_1,n_2}=y_{n_1,n_2}^{2}
\end{cases},
\end{align}
for $n_1 = 1,2,\dots, N_1$ and $n_2 = 1,2,\dots, N_2$. Then, the equivalent position matrix is given by
\begin{equation}\label{epm}
{\bf{\hat P}} = \left[ {\Big[ {\begin{array}{@{}c@{}}
{{{\hat x}_{1,1}}}\\
{{{\hat y}_{1,1}}}
\end{array}} \Big],...,\Big[ {\begin{array}{@{}c@{}}
{{{\hat x}_{{N_1},1}}}\\
{{{\hat y}_{{N_1},1}}}
\end{array}} \Big],...,\Big[ {\begin{array}{@{}c@{}}
{{{\hat x}_{{N_1},{N_2}}}}\\
{{{\hat y}_{{N_1},{N_2}}}}
\end{array}} \Big]} \right] \in \{0,1\}^{2 \times N_1N_2}.
\end{equation}

\subsection{Virtual Angle Sampling}
In conventional PMI codebooks, the beam bases are constructed from array response vectors oversampled by factors of $O_1$ and $O_2$ along the horizontal and vertical dimensions, which have $N_1$ and $N_2$ antennas, respectively. This yields a total of $N_1O_1 \times N_2O_2$ beam bases, i.e.,
\begin{equation}\label{vmm}
 {\bf{v}}_{{m_1},m_2}^{\rm{conv}}\triangleq\left[ {\bf{u}}_{m_2}^{\rm{conv}}, e^{j\frac{2\pi {m_1}}{O_1N_1}}{\bf{u}}_{m_2}^{\rm{conv}},\cdots, e^{j\frac{2\pi {m_1}(N_1-1)}{O_1N_1}}{\bf{u}}_{m_2}^{\rm{conv}} \right]^T,
\end{equation}
for ${m_1}=0,1,\ldots,N_1O_1-1$ and ${m_2}=0,1,\ldots,N_2O_2-1$, where  ${\bf{v}}_{{m_1},m_2}^{\rm{conv}}\in \mathbb{C}^{N_1N_2 \times 1}$ with
\begin{equation}
{\bf{u}}_{m_2}^{\rm{conv}}\triangleq\left[ 1, \; e^{j\frac{2\pi {m_2}}{O_2N_2}  },\; \cdots,\; e^{j\frac{2\pi {m_2}(N_2-1)}{O_2N_2}  }\right] \in \mathbb{C}^{1\times N_2}.
\end{equation}

 \begin{figure}[t]
\centering
\includegraphics[width=3.2in]{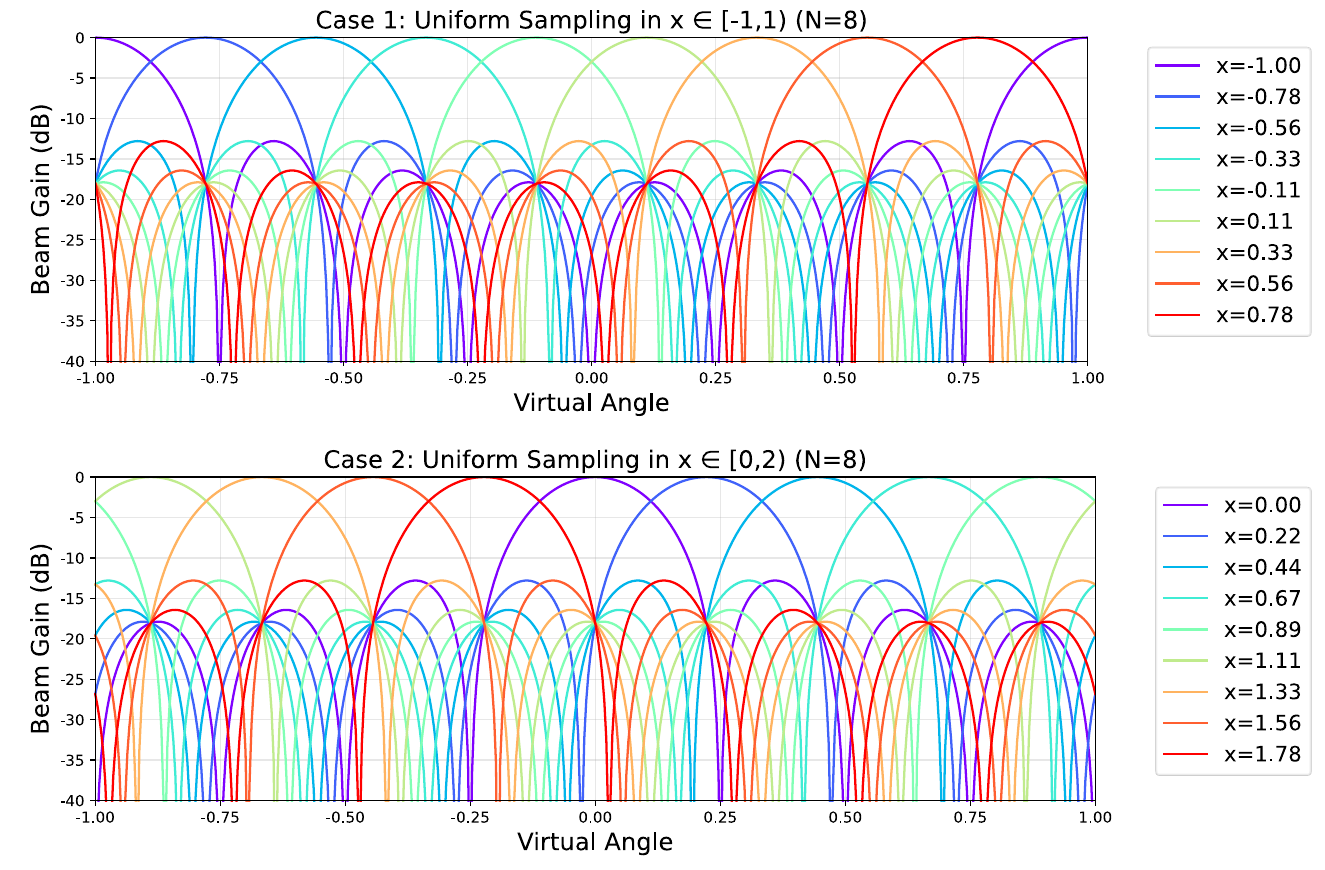}
\caption{Comparison of beam patterns of $ {\bf{a}}_{\rm{FPA}}$ in \eqref{xfpa} under sampling schemes over $x\in[-1,1)$ and $x\in[0,2)$.}\label{fpas}
\vspace{-12pt}
\end{figure}

Let $\bar{\varphi} \triangleq \cos\theta\sin\varphi$ and $\bar{\theta} \triangleq \sin\theta$ denote the virtual azimuth and elevation angles, respectively. The conventional array response for a half-wavelength-spaced uniform planar array can then be expressed as
\begin{equation}
\begin{aligned}
 {\bf{a}}_t^{\rm{conv}}&=\left[ 1, \; e^{j\pi\bar\varphi },\; \cdots,\; e^{j(N_1-1)\pi\bar\varphi}  \right]^T \\
 &\qquad \qquad \otimes \left[ 1, \; e^{j\pi\bar  \theta  },\; \cdots,\; e^{j(N_2-1)\pi\bar  \theta}  \right]^T,   
\end{aligned}
\end{equation}
where $\otimes$ is the Kronecker product operator.

By comparing the beam bases with the array response vectors, we observe that the codebook design in the 3GPP specification effectively performs the following substitution:
\begin{equation}
\bar\varphi \rightarrow \frac{2m_1}{O_1N_1},\quad \bar\theta \rightarrow \frac{2m_2}{O_2N_2}.
\end{equation}
While the physical virtual angles typically satisfy
\begin{equation}
\bar\varphi \in [-1,1],\quad \bar\theta\in [-1,1],
\end{equation}
the corresponding quantization grid in the codebook spans
\begin{equation}
\frac{2m_1}{O_1N_1}\in [0,2), \quad \frac{2m_2}{O_2N_2} \in [0,2).
\end{equation}

For a conventional FPA array with equally spaced phase differences, this shift in the sampling interval merely results in a rotation of the beam directions and does not affect the beam pattern shape. To illustrate this, we consider the following beamforming vector:
\begin{equation}\label{xfpa}
 {\bf{a}}_{\rm{FPA}} =\left[ 1, \; e^{j\pi x },\; \cdots,\; e^{j(N-1)\pi x}  \right]^T.
\end{equation}

Following the same convention as the 3GPP protocol that includes only the left endpoint, we sample $x$ uniformly over $[-1,1)$ and $[0,2)$, respectively, to construct $N$ beams. As depicted in Fig.~\ref{fpas}, both sets of beams fully cover the entire virtual angle domain $[-1,1]$, exhibiting identical beam patterns up to a spatial translation.

\begin{figure}[t]
\centering
\includegraphics[width=3.1in]{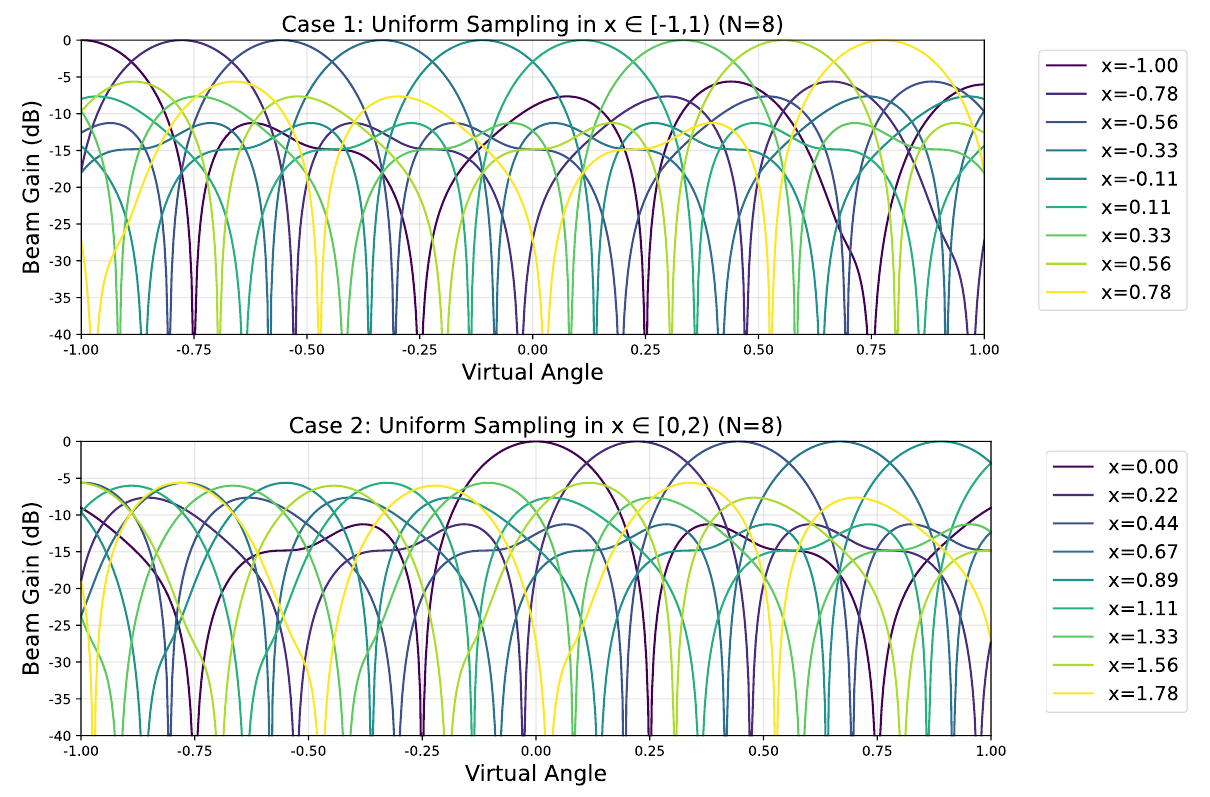}
\caption{Comparison of beam patterns of $ {\bf{a}}_{\rm{MA}}$ in \eqref{xma} under sampling schemes over $x\in[-1,1)$ and $x\in[0,2)$.}\label{mas}
\vspace{-12pt}
\end{figure}

Nevertheless, we emphasize that \emph{this legacy codebook sampling strategy is not directly applicable to MA arrays}, where the non-uniform antenna spacing fundamentally alters the array response. Consider the following beamforming vector:
\begin{equation}\label{xma}
 {\bf{a}}_{\rm{MA}} =\left[  e^{j{\pi}d_sx\hat y_{1} }, \; e^{j{\pi}d_sx(2+\hat y_2) },\; \cdots,\; e^{j{\pi}d_sx(2N-2+\hat y_N) }  \right]^T,
\end{equation}
where $\{\hat{y}_{n}\}_{n=1}^N \in \{0,1\}$ denote the equivalent antenna positions. When these positions are neither all zeros nor all ones, the non-uniform spacing introduces a position-dependent phase term that breaks the translational invariance of the beam pattern.  As demonstrated in Fig.~\ref{mas}, a significant discrepancy emerges between these two sampling schemes for non-uniformly spaced arrays. In particular, the beams constructed from the interval $x \in [1,2)$ fail to adequately cover the virtual angle region $[-1,0)$, revealing a limitation of the conventional quantization approach when applied to MA architectures.

\subsection{Precoding Matrix Structure}
Based on the equivalent position matrix and the virtual angle sampling, the MA-based precoding matrix can be constructed using a structure similar to the conventional Type II codebook, while incorporating the position-dependent beam bases.

By substituting the quantized virtual angles into \eqref{maarray}, the MA beam basis can be written as
\begin{equation}\label{eq:ma_beam_basis}
\mathbf{v}_{m_1,m_2}^{\rm{ma}}(\hat{\mathbf P}) \!=\!
\left[
\begin{array}{c}
e^{j\pi d_s\left[
\substack{
\hat{x}_{1,1}\left(\frac{2m_1}{O_1N_1}-1\right)\\
{}+\hat{y}_{1,1}\left(\frac{2m_2}{O_2N_2}-1\right)}
\right]}\\[6pt]
\vdots\\[4pt]
e^{j\pi d_s\left[
\substack{
(2N_1-2+\hat{x}_{N_1,1})\left(\frac{2m_1}{O_1N_1}-1\right)\\
{}+\hat{y}_{N_1,1}\left(\frac{2m_2}{O_2N_2}-1\right)}
\right]}\\[6pt]
\vdots\\[4pt]
e^{j\pi d_s\left[
\substack{
(2n_1-2+\hat{x}_{n_1,n_2})\left(\frac{2m_1}{O_1N_1}-1\right)\\
{}+(2n_2-2+\hat{y}_{n_1,n_2})\left(\frac{2m_2}{O_2N_2}-1\right)}
\right]\!}\\[6pt]
\vdots\\[4pt]
e^{j\pi d_s\left[
\substack{
\hat{x}_{1,N_2}\left(\frac{2m_1}{O_1N_1}-1\right)\\
{}+(2N_2-2+\hat{y}_{1,N_2})\left(\frac{2m_2}{O_2N_2}-1\right)}
\right]\!\!}\\[6pt]
\vdots\\[4pt]
e^{j\pi d_s\left[
\substack{
(2N_1-2+\hat{x}_{N_1,N_2})\left(\frac{2m_1}{O_1N_1}-1\right)\\
{}+(2N_2-2+\hat{y}_{N_1,N_2})\left(\frac{2m_2}{O_2N_2}-1\right)}
\right]\!}
\end{array}
\right].
\end{equation}
Here, $m_1=0,\ldots,N_1O_1-1$ and $m_2=0,\ldots,N_2O_2-1$. The entries follow the ordering of the position matrix in \eqref{epm}, with $n_1$ varying first. \emph{It is worth noting that the MA beam basis in \eqref{eq:ma_beam_basis} cannot be decomposed into the repeated-block form of the regular codebook in \eqref{vmm}, which is equivalent to a Kronecker product of horizontal and vertical vectors.} The position offsets $\hat{x}_{n_1,n_2}$ and $\hat{y}_{n_1,n_2}$ can vary independently across MA pairs, coupling the horizontal and vertical phase responses.

In the PMI precoding matrix structure, each beamforming vector is constructed as a linear combination of $L_b$ beam basis vectors. Let $\mathbf{v}_{m_1^{(i)},m_2^{(i)}}^{\rm{ma}}(\hat{\mathbf P})$ denote the $i$-th selected MA beam basis in \eqref{eq:ma_beam_basis}, for $i=0,1,\ldots,L_b-1$. The MA-based precoding matrix structure for layer $s$ is then defined as
\begin{equation}\label{ma_precoding}
 \tilde{\mathbf w}_{s} \triangleq \frac{1}{{\sqrt { \beta _s }  }}\left[ {\begin{array}{*{20}{c}}
{\sum\limits_{i = 0}^{L_b - 1} {a_{s,i}^1 \cdot {\bf{v}}_{m_1^{(i)},m_2^{(i)}}^{\rm{ma}}(\hat{\mathbf P})} }\\
{\sum\limits_{i = 0}^{L_b - 1} {a_{s,i}^2 \cdot {\bf{v}}_{m_1^{(i)},m_2^{(i)}}^{\rm{ma}}(\hat{\mathbf P})} }
\end{array}} \right],
\end{equation}
where $\beta_s$ is the power scaling coefficient, and the combination weights $a_{s,i}^1$ and $a_{s,i}^2$ are defined following the legacy codebook, i.e.,
\begin{equation}\label{coeff}
a_{s,i}^1 = p_{s,i}\,\varphi_{s,i}, \quad
a_{s,i}^2 = p_{s,i+L_b}\,\varphi_{s,i+L_b},
\end{equation}
where $p_{s,i}$ and $\varphi_{s,i}$ denote the amplitude coefficient and the phase coefficient, respectively, for the $i$-th beam basis of layer $s$. The superscripts $1$ and $2$ correspond to the two antenna polarizations, whereas the index $i+L_b$ denotes the $i$-th beam of the second polarization.

In the legacy 3GPP framework, the PMI indication information mainly consists of two categories, $i_1$ and $i_2$. Specifically, $i_1$ indicates the parameters for the entire frequency band, such as beam selection and amplitude, whereas $i_2$ represents parameters that can vary across subbands, such as phase information. More specifically, the selected beam indices $(m_1^{(i)}, m_2^{(i)})$ are implicitly conveyed via the combinatorial indicators $i_{1,1}$ and $i_{1,2}$. The amplitude coefficients are reported through
\begin{equation}
\begin{aligned}
& i_{1,4,s} = \left[k_{s,0}, k_{s,1}, \ldots, k_{s,2L_b-1}\right], \; k_{s,i} \in \{0,1,\ldots,7\},
\end{aligned}
\end{equation}
where the mappings from $k_{s,i}$ to $p_{s,i}$ follow Table 5.2.2.2.3-1 of 3GPP Technical Specification 38.214~\cite{38.214}. For phase-shift keying (PSK), the phase coefficient $\varphi_{s,i}$ is defined as
\begin{equation}
\varphi_{s,i} = e^{j\frac{2\pi c_{s,i}}{N_{\rm PSK}}},
\end{equation}
where $c_{s,i} \in \{0,1,\ldots,N_{\rm PSK}-1\}$ is the phase indicator and the PSK alphabet size $N_{\rm PSK} \in \{4,8\}$ is configured by the higher-layer parameter \emph{phaseAlphabetSize}. The phase indicators for layer $s$ are reported through $i_{2,1,s} = [c_{s,0}, c_{s,1}, \ldots, c_{s,2L_b-1}]$. Note that $i_1$ and $i_2$ also contain some other sub-indices, which are omitted here as they are not relevant to the scope of this paper.

\subsection{Antenna Positions Indicator}\label{apindicator}
In addition to the conventional indicators, the proposed MA-based PMI introduces a new indicator $i_{3}$ to convey the equivalent position matrix $\hat{\mathbf P}$. To support trade-offs between feedback overhead and positioning flexibility, we design three alternative options for the indication of the equivalent position matrix, as detailed below.

\subsubsection{Bitmap Indicator}

Since $\hat{\mathbf P} \in \{0,1\}^{2 \times N_1N_2}$, the most straightforward approach is to encode the entire position matrix as a binary bitmap. In this scheme, $i_{3}$ directly represents the $2N_1N_2$ binary entries of $\hat{\mathbf P}$, which offers the highest degree of freedom in position configuration. However, this comes at the cost of requiring $2N_1N_2$ bits for feedback. Given that the total PMI payload in the existing 5G Type II codebook typically does not exceed 1000 bits, this bitmap-based indicator may incur prohibitively high overhead, especially for large-scale antenna arrays.

\subsubsection{Cartesian Indicator}

To reduce the feedback overhead, we propose a Cartesian decomposition scheme that exploits the separable structure of the planar MA array. In this scheme, we define two index sets
\begin{equation}
\mathcal{I}_x \triangleq \{1, 2, \ldots, N_1\}, \quad \mathcal{I}_y \triangleq \{1, 2, \ldots, N_2\}.
\end{equation}
The corresponding position mapping vectors are
\begin{equation}\label{posimap}
\mathbf{p}_x = [\hat{x}_{1}, \hat{x}_{2}, \ldots, \hat{x}_{N_1}]^T, \quad
\mathbf{p}_y = [\hat{y}_{1}, \hat{y}_{2}, \ldots, \hat{y}_{N_2}]^T,
\end{equation}
where $\hat{x}_{n_1}$ denotes the horizontal position associated with index $n_1 \in \mathcal{I}_x$, and $\hat{y}_{n_2}$ denotes the vertical position associated with index $n_2 \in \mathcal{I}_y$. The set of all possible antenna index pairs is then obtained via the Cartesian product
\begin{equation}
 \mathcal{I}_x \times \mathcal{I}_y
= \left\{ (n_1, n_2) \mid n_1 \in \mathcal{I}_x,\; n_2 \in \mathcal{I}_y \right\}.
\end{equation}
The position of the $(n_1,n_2)$-th antenna is simplified by
\begin{equation}
\hat{x}_{n_1,n_2} = \hat{x}_{n_1}, \quad \text{for all } n_2 = 1,2,\ldots,N_2
\end{equation}
and
\begin{equation}
\hat{y}_{n_1,n_2} = \hat{y}_{n_2}, \quad \text{for all } n_1 = 1,2,\ldots,N_1.
\end{equation}

This implies that all antennas in the same column share the same horizontal indicator $\hat{x}_{n_1}$, while all antennas in the same row share the same vertical indicator $\hat{y}_{n_2}$. Consequently, the equivalent position matrix in \eqref{epm} is fully characterized by $\mathbf{p}_x$ and $\mathbf{p}_y$, which can be expressed as
\begin{equation}
\hat{\mathbf{P}} = \left[ \mathbf{1}_{N_2} \otimes \mathbf{p}_x,\; \mathbf{p}_y \otimes \mathbf{1}_{N_1} \right]^T
\in \{0,1\}^{2 \times N_1 N_2},
\end{equation}
where $\mathbf{1}_N$ denotes the length-$N$ all-one column vector. This scheme significantly reduces the overhead compared to the full bitmap approach, requiring only $N_1 + N_2$ bits for feedback, albeit at the cost of reduced flexibility in position representation. It remains practically meaningful as it decouples the position optimization in three-dimensional beamforming into independent horizontal and vertical two-dimensional beamforming problems, which aligns well with the separable nature of planar array beamforming.

\begin{table*}
\centering
\caption{Example of MA position selection indexing for $N_1N_2 = 8$, $N_m = 4$}
\label{tab:comb_mapping}
\renewcommand{\arraystretch}{1.3}
\begin{tabular}{c|c|c|c|c|c}
\hline
$\{p^{(1)}, p^{(2)}, p^{(3)}, p^{(4)}\}$ & 
$C(8-p^{(1)},4)$ & 
$C(8-p^{(2)},3)$ & 
$C(8-p^{(3)},2)$ & 
$C(8-p^{(4)},1)$ & 
$i_{3,1}$ \\
\hline
$\{1, 2, 3, 4\}$ & 
$C(7,4)=35$ & 
$C(6,3)=20$ & 
$C(5,2)=10$ & 
$C(4,1)=4$ & 
$35+20+10+4=69$ \\
$\{1, 2, 3, 5\}$ & 
$C(7,4)=35$ & 
$C(6,3)=20$ & 
$C(5,2)=10$ & 
$C(3,1)=3$ & 
$35+20+10+3=68$ \\
$\{1, 2, 3, 6\}$ & 
$C(7,4)=35$ & 
$C(6,3)=20$ & 
$C(5,2)=10$ & 
$C(2,1)=2$ & 
$35+20+10+2=67$ \\
$\vdots$ & $\vdots$ & $\vdots$ & $\vdots$ & $\vdots$ & $\vdots$ \\
$\{4, 5, 7, 8\}$ & 
$C(4,4)=1$ & 
$C(3,3)=1$ & 
$C(1,2)=0$ & 
$C(0,1)=0$ & 
$1+1+0+0=2$ \\
$\{4, 6, 7, 8\}$ & 
$C(4,4)=1$ & 
$C(2,3)=0$ & 
$C(1,2)=0$ & 
$C(0,1)=0$ & 
$1+0+0+0=1$ \\
$\{5, 6, 7, 8\}$ & 
$C(3,4)=0$ & 
$C(2,3)=0$ & 
$C(1,2)=0$ & 
$C(0,1)=0$ & 
$0+0+0+0=0$ \\
\hline
\end{tabular}
\vspace{-8pt}
\end{table*}

\subsubsection{Partial Selection Indicator}
As a more flexible approach, we propose a partial selection indicator that reports the positions of only a subset of $N_m$ MA pairs $\{(p_1^{(n)}, p_2^{(n)})\}_{n=1}^{N_m}$, selected from the total $N_1N_2$ available pairs, where $N_m \leq N_1N_2$, $p_1^{(n)} \in \{1,\ldots,N_1\}$, and $p_2^{(n)} \in \{1,\ldots,N_2\}$. The unselected MA pairs are set according to the default configuration in \eqref{default}. In this scheme, $i_{3}$ is further divided into
\begin{equation}
i_{3} = [i_{3,1},\; i_{3,2}],
\end{equation}
where $i_{3,1}$ indicates the selected MA positions, and $i_{3,2}$ conveys the position information for the selected pairs. Specifically, $i_{3,1}$ is a combinatorial index defined as
\begin{equation}
i_{3,1} \in \left\{0, 1, \ldots, C(N_1N_2, N_m) - 1\right\},
\end{equation}
where $C(x,y)$ denotes the binomial coefficient representing the number of ways to choose $y$ elements from a set of $x$ elements, i.e.,
\begin{equation}
C(x,y) = \frac{x!}{y!(x-y)!}, \quad x \geq y.
\end{equation}

The indicator $i_{3,1}$ encodes the combination of $N_m$ selected MA pairs among the $N_1N_2$ available positions. To compute $i_{3,1}$ from the selected MA pairs, the UE first converts each two-dimensional pair index to a global index $p^{(n)} = p_1^{(n)} + N_1(p_2^{(n)}-1)$ for $n = 1, 2, \ldots, N_m$, where $p^{(n)} \in \{1, 2, \ldots, N_1N_2\}$. The selected global indices are then sorted in ascending order and re-indexed such that
\begin{equation}
p^{(1)} < p^{(2)} < \cdots < p^{(N_m)}.
\end{equation}
The combinatorial index $i_{3,1}$ is then computed as
\begin{equation}
i_{3,1} = \sum_{n=1}^{N_m} C\left( N_1 N_2 - p^{(n)}, N_m - n + 1 \right),
\label{eq:encode_comb}
\end{equation}
where  $C(x, y)=0$ if $x < y$. In essence, this formula assigns each combination a reverse-lexicographic index: when all combinations are sorted in ascending lexicographic order, the index equals the number of combinations that appear after it. This encoding maps each unique combination to a unique integer in the range $[0, C(N_1N_2, N_m)-1]$. To illustrate the combinatorial indexing, we provide an example with $N_1N_2 = 8$ available positions and $N_m = 4$ selected pairs. The mapping between combinations and their indices is shown in Table~\ref{tab:comb_mapping}.

Upon receiving $i_{3,1}$, the BS recovers the sorted global indices $\{p^{(n)}\}_{n=1}^{N_m}$ by reversing the encoding procedure in \eqref{eq:encode_comb}. The decoding is performed greedily as follows. Let $R_n$ denote the remaining combinatorial index at step $n$, with $R_1 = i_{3,1}$. For $n = 1, 2, \ldots, N_m$, the BS finds the largest integer $x^*$ in the range
\begin{equation}
x^* \in \left\{ N_m - n, \ldots, N_1N_2 - n \right\}
\end{equation}
such that
\begin{equation}
C(x^*, N_m-n+1) \leq R_n.
\end{equation}
The selected global index is then recovered as
\begin{equation}
p^{(n)} = N_1 N_2 - x^*,
\end{equation}
and the remaining index is updated by
\begin{equation}
R_{n+1} = R_n - C(x^*, N_m-n+1).
\end{equation}
This process is repeated sequentially until all $N_m$ global indices are recovered. The selected two-dimensional pair indices are then obtained as
\begin{equation}
p_1^{(n)} = 1 + (p^{(n)}-1) \bmod N_1, \;\;
p_2^{(n)} = 1 + \left\lfloor\frac{p^{(n)}-1}{N_1}\right\rfloor.
\end{equation}

The second sub-indicator $i_{3,2}$ occupies $2N_m$ bits, encoding the binary position $\{\hat{x}_{p_1^{(n)},p_2^{(n)}}, \hat{y}_{p_1^{(n)},p_2^{(n)}}\}_{n=1}^{N_m}$ for the selected pairs. The total overhead of this scheme is $\left\lceil \log_2 C(N_1N_2, N_m) \right\rceil + 2N_m$ bits.

This position selection indexing scheme follows the same reverse-lexicographic mapping adopted by the 3GPP standard for beam combination indication. This choice facilitates implementation by leveraging existing UE modules.

\section{PMI-related Problems and Solutions}\label{sec_IV}
In the previous section, we proposed a PMI codebook for MA systems that facilitates the low-overhead reporting of antenna positions and precoding matrices. This section is devoted to the UE-side computation of the corresponding PMI parameters. We first formalize the optimization problem that the UE must solve, and then present a low-complexity approach that complies with the processing capabilities of UEs and the stringent latency constraints of the feedback channel.

\subsection{Problem Formulation}

Given the PMI codebook and feedback mechanism established above, the UE must solve an optimization problem to determine the optimal PMI parameters for the current channel realization. Let $\mathbf{H} \in \mathbb{C}^{N_R \times N_T}$ denote the downlink channel matrix. The feasible region of the equivalent position matrix is denoted by $\mathcal{P}$, which depends on the chosen position indication scheme (e.g., bitmap, Cartesian, partial selection, or other potential schemes). For each valid $\hat{\mathbf P} \in \mathcal{P}$, the MA-specific beam basis set $\mathcal{V}(\hat{\mathbf P})$ is constructed from \eqref{eq:ma_beam_basis}, i.e.,
\begin{equation}\label{bases}
{\cal V}(\hat {\bf{P}}) = \left\{ {{\bf{v}}_{{m_1},{m_2}}^{{\rm{ma}}}(\hat {\bf{P}})\left| {\begin{array}{*{20}{c}}
{{m_1} = 0,1, \ldots ,{N_1}{O_1} - 1}\\
{{m_2} = 0,1, \ldots ,{N_2}{O_2} - 1}
\end{array}} \right.} \right\}.
\end{equation}

The UE must select $L_b$ beam bases from $\mathcal{V}(\hat{\mathbf P})$ and determine the corresponding combination coefficients to construct the precoding matrix. Following the MA-based precoding structure in \eqref{ma_precoding}, the precoding matrix is expressed as
\begin{equation}
\mathbf{W}(\hat{\mathbf P}, \mathcal{B}, \mathcal{A}) = \left[ \mathbf{w}_1(\hat{\mathbf P}, \mathcal{B}, \mathcal{A}), \ldots, \mathbf{w}_{\nu}(\hat{\mathbf P}, \mathcal{B}, \mathcal{A}) \right],
\end{equation}
where for layer $s=1,\ldots,\nu$, we have
\begin{equation}
 \mathbf{w}_{s}(\hat{\mathbf P}, \mathcal{B}, \mathcal{A}) = \frac{1}{{\sqrt { \beta _s }  }}\left[ {\begin{array}{*{20}{c}}
{\sum\limits_{i = 0}^{L_b - 1} {a_{s,i}^1 \cdot {\bf{v}}_{m_1^{(i)},m_2^{(i)}}^{\rm{ma}}(\hat{\mathbf P})} }\\
{\sum\limits_{i = 0}^{L_b - 1} {a_{s,i}^2 \cdot {\bf{v}}_{m_1^{(i)},m_2^{(i)}}^{\rm{ma}}(\hat{\mathbf P})} }
\end{array}} \right].
\end{equation}

The optimization variables of PMI are defined as follows:
\begin{itemize}
\item $\hat{\mathbf P} \in \mathcal{P}$ denotes the equivalent position matrix, which determines the MA-specific beam basis $\mathbf{v}_{m_1,m_2}^{\rm{ma}}(\hat{\mathbf P})$.
\item $\mathcal{B} = \{(m_1^{(i)}, m_2^{(i)})\}_{i=0}^{L_b-1} \in \mathcal{S}$ denotes the set of $L_b$ selected beam index pairs, where each pair $(m_1^{(i)}, m_2^{(i)})$ corresponds to the $i$-th beam basis $\mathbf{v}_{m_1^{(i)},m_2^{(i)}}^{\rm{ma}}(\hat{\mathbf P})$.
\item $\mathcal{A} = \{a_{s,i}^1, a_{s,i}^2\}_{s=1, i=0}^{\nu, L_b-1} \in \mathcal{Q}$ denotes the set of combination coefficients, where for layer $s$ and beam $i$, $a_{s,i}^1$ and $a_{s,i}^2$ are the weighting coefficients applied to the selected beam basis for the two antenna polarizations.
\end{itemize}
The feasible sets $\mathcal{S}$ and $\mathcal{Q}$ encapsulate all valid combinations of beam selections and quantized coefficients, respectively. The power scaling coefficient $\beta_s$ in \eqref{ma_precoding} is chosen such that the total transmit power satisfies $\operatorname{Tr}(\mathbf{W}^{H}\mathbf{W}) = P$.

The objective of the UE is to select the PMI variables that maximize the downlink achievable rate. Substituting $\mathbf{W}(\hat{\mathbf P}, \mathcal{B}, \mathcal{A})$ into \eqref{eq:mutual_info}, we formulate the problem as
\begin{equation*}
\begin{split}
\rm{(P0)}:\;\;\max_{\hat{\mathbf P}, \mathcal{B}, \mathcal{A}} \quad 
& \log_2 \det\left( \mathbf{I}_{\nu} + \frac{1}{\sigma_n^2} \mathbf{W}^{H} \mathbf{H}^{H} \mathbf{H} \mathbf{W} \right), \\
\text{s.t.} \quad 
& \mathbf{W} \triangleq \mathbf{W}(\hat{\mathbf P}, \mathcal{B}, \mathcal{A}), \\
& \mathbf{H} \triangleq \mathbf{H}(\hat{\mathbf P}), \\
& \hat{\mathbf P} \in \mathcal{P},\; \mathcal{B} \in \mathcal{S},\; \mathcal{A} \in \mathcal{Q}.
\end{split}
\end{equation*}

The optimization in $\rm{(P0)}$ is a discrete combinatorial optimization problem with a non-convex objective function. The non-convexity arises from the nonlinear dependence of the channel matrix $\mathbf{H}(\hat{\mathbf P})$ on the position matrix $\hat{\mathbf P}$ through the array response vectors in \eqref{maarray}, as well as the coupling between the beam bases and the combination coefficients in the achievable rate expression. The discrete nature of $\hat{\mathbf P}$ (binary entries), $\mathcal{B}$ (beam selection indices), and $\mathcal{A}$ (quantized coefficients) significantly complicates the optimization, rendering the problem intractable for exhaustive search. Although some existing works decompose the problem via algorithms such as block coordinate descent~\cite{sun2024sum} and then employ gradient descent~\cite{zhu2023movable}, adaptive moment estimation~\cite{guo2025flexible}, or particle swarm optimization~\cite{xiao2024multiuser, irshad2025optimizing} and other heuristic methods to update the optimization variables~\cite{liu2025general,zhang2025position}, their complexity for reaching a high-quality solution is generally high and incompatible with the processing capabilities of UEs and the latency requirements of the feedback channel. 

In this work, we propose a three-stage method that decomposes the problem into three successive subproblems: beam selection, antenna position optimization, and computation of the combination coefficients, thereby enabling efficient implementation in real-world systems.

\subsection{Beam Selection for Proposed MA Codebook}\label{subsec:beam_selection}

According to \eqref{bases}, the single-polarization beam basis in the MA codebook is given by
\begin{equation}
\mathbf{v}_{m_1,m_2}^{\mathrm{ma}}(\hat{\mathbf{P}})
\in \mathbb{C}^{N_1N_2\times 1},
\quad \forall m_1, m_2.
\end{equation}
Let $N_B=N_1O_1N_2O_2$ denote the total number of single-polarization candidate beams. We construct the single-polarization dictionary as
\begin{equation}
\boldsymbol{\Phi}(\hat{\mathbf{P}})
=
\left[
\mathbf{v}_{0,0}^{\mathrm{ma}}(\hat{\mathbf{P}}),
\ldots,
\mathbf{v}_{N_1O_1-1,N_2O_2-1}^{\mathrm{ma}}(\hat{\mathbf{P}})
\right]
\in \mathbb{C}^{N_1N_2\times N_B}.
\end{equation}
Considering the dual-polarized precoding structure in \eqref{ma_precoding}, the precoding vector of each layer is formed by linearly combining the same set of beam bases on the two polarizations. To this end, we define the polarization-expanded dictionary
\begin{equation}
\bar{\boldsymbol{\Phi}}(\hat{\mathbf{P}})
=
\begin{bmatrix}
\boldsymbol{\Phi}(\hat{\mathbf{P}}) & \mathbf{0}\\
\mathbf{0} & \boldsymbol{\Phi}(\hat{\mathbf{P}})
\end{bmatrix}
\in \mathbb{C}^{N_T\times 2N_B}.
\end{equation}
Equivalently, the two polarization atoms associated with the \(i\)-th beam can be written as
\begin{equation}
\bar{\boldsymbol{\phi}}_{i,1}
=
\begin{bmatrix}
\mathbf{v}_i(\hat{\mathbf{P}})\\
\mathbf{0}
\end{bmatrix},
\;
\bar{\boldsymbol{\phi}}_{i,2}
=
\begin{bmatrix}
\mathbf{0}\\
\mathbf{v}_i(\hat{\mathbf{P}})
\end{bmatrix},
\;
i=1,2,\ldots,N_B .
\end{equation}

From \eqref{eq:channel_field_response}, the dual-polarized channel field response matrix satisfies
\begin{equation} 
\mathbf{H}^{H}(\mathbf{P})
=
\begin{bmatrix}
\mathbf{A}_T\boldsymbol{\Sigma}^{(1)H}\mathbf{A}_R^{H} & \mathbf{0}\\
\mathbf{0} & \mathbf{A}_T\boldsymbol{\Sigma}^{(2)H}\mathbf{A}_R^{H}
\end{bmatrix}.
\end{equation}
Therefore, the column space of \(\mathbf{H}^{H}(\mathbf{P})\) is contained in the column space of the transmit-side steering matrix
\begin{equation}
\bar{\mathbf{A}}_T
=
\begin{bmatrix}
\mathbf{A}_T & \mathbf{0}\\
\mathbf{0} & \mathbf{A}_T
\end{bmatrix}
\in \mathbb{C}^{N_T\times 2L}.
\end{equation}
Consequently, the columns of the optimal precoding matrix \(\mathbf{W}\) should lie as much as possible in the column space of \(\bar{\mathbf{A}}_T\). In other words, the beam selection objective can be transformed into selecting \(L_b\) beam indices from the codebook dictionary \(\bar{\boldsymbol{\Phi}}(\hat{\mathbf{P}})\), i.e., \(2L_b\) polarization atoms, such that their linearly spanned subspace approximates the effective column space as closely as possible. In our implementation, we adopt the array response vectors with uniform phase for beam selection. Then \(\mathbf{A}_T\) can be written as
\begin{equation}\label{AT}
\mathbf{A}_T
=
\left[
\mathbf{a}_t(\theta_1,\varphi_1),
\mathbf{a}_t(\theta_2,\varphi_2),
\ldots,
\mathbf{a}_t(\theta_L,\varphi_L)
\right],
\end{equation}
where
\begin{equation}\label{at_uniform}
\begin{aligned}
\mathbf{a}_t(\theta_l,\varphi_l)
&=
\left[
e^{j2\pi d_s\left[(n_1-1)\cos\theta_l\sin\varphi_l+(n_2-1)\sin\theta_l\right]}
\right]^{T},
\end{aligned}
\end{equation}
for $n_1=1,\dots,N_1$, $n_2=1,\dots,N_2$, and $l=1,\dots,L$.

To construct a low-dimensional beam selection target, we retain the first $\nu$ paths in the combined-energy ordering defined above, assuming $\nu\leq L$. The observation matrix contains the corresponding path components for both polarizations and is given by
\begin{equation}
\mathbf{Y}
=
\begin{bmatrix}
\mathbf{A}_T\boldsymbol{\Sigma}^{(1)H}(:,1:\nu) & \mathbf{0}\\
\mathbf{0} & \mathbf{A}_T\boldsymbol{\Sigma}^{(2)H}(:,1:\nu)
\end{bmatrix}\in \mathbb{C}^{N_T\times 2\nu},
\end{equation}
where $\boldsymbol{\Sigma}^{(p)H}(:,1:\nu)$ contains the first $\nu$ columns of $\boldsymbol{\Sigma}^{(p)H}$ for polarization $p$. The resulting $2\nu$ columns form a path-based approximation to the transmit-side channel subspace. The beam selection is formulated as the following sparse approximation problem:
\begin{equation}
\begin{aligned}
\mathrm{(P1)}:\;
\min_{\mathbf{X}}\quad
&
\left\|
\mathbf{Y}
-
\bar{\boldsymbol{\Phi}}(\hat{\mathbf{P}})\mathbf{X}
\right\|_F^2\\
\text{s.t.}\quad
&
\|\mathbf{X}\|_{0,\mathrm{row}}\le 2L_b,\\
& |\operatorname{supp}(\mathbf{X})|=L_b,
\end{aligned}
\end{equation}
where $\operatorname{supp}(\mathbf{X})$ represents the support set of the $L_b$ beam indices. Here, \(\mathbf{X}\in\mathbb{C}^{2N_B\times 2\nu}\) is row-sparse: only the \(2L_b\) rows corresponding to the selected \(L_b\) beams are non-zero.

The above problem is a multiple-measurement-vector sparse approximation problem, and we propose a DP-SOMP algorithm. Initialize
\begin{equation}
\mathcal{B}_0=\varnothing,\qquad
\mathbf{R}_0=\mathbf{Y} .
\end{equation}
At the \(k\)-th iteration, \(k=1,2,\ldots,L_b\), the beam index most correlated with the current residual is selected as
\begin{equation*}
i_k
=
\arg\max_{i\in\{1,\ldots,N_B\}\setminus\mathcal{B}_{k-1}}
\left(
\left\|
\bar{\boldsymbol{\phi}}_{i,1}^{H}
\mathbf{R}_{k-1}
\right\|_F^2
+
\left\|
\bar{\boldsymbol{\phi}}_{i,2}^{H}
\mathbf{R}_{k-1}
\right\|_F^2
\right).
\end{equation*}
It is worth noting that, unlike conventional simultaneous orthogonal matching pursuit~\cite{tropp2006algorithms}, we adopt a new matching criterion, which selects the atom by jointly considering the sum of the matching energies of the two polarizations, rather than directly performing matching on the observation matrix. The support set is then updated as
\begin{equation}
\mathcal{B}_k
=
\mathcal{B}_{k-1}\cup\{i_k\}.
\end{equation}
Afterwards, the least-squares problem is solved by
\begin{equation}
\begin{aligned}
 \mathbf{X}_k
&=
\arg\min_{\mathbf{X}}
\left\|
\mathbf{Y}
-
\bar{\boldsymbol{\Phi}}_{\mathcal{B}_k}(\hat{\mathbf{P}})
\mathbf{X}
\right\|_F^2
\\&=
\left(
\bar{\boldsymbol{\Phi}}_{\mathcal{B}_k}^{H}
\bar{\boldsymbol{\Phi}}_{\mathcal{B}_k}
\right)^{-1}
\bar{\boldsymbol{\Phi}}_{\mathcal{B}_k}^{H}
\mathbf{Y} .   
\end{aligned}
\end{equation}
The residual is updated as
\begin{equation}
\mathbf{R}_k
=
\mathbf{Y}
-
\bar{\boldsymbol{\Phi}}_{\mathcal{B}_k}(\hat{\mathbf{P}})
\mathbf{X}_k .
\end{equation}
The procedure stops when \(k=L_b\), and the outputs are
\begin{equation}
\mathcal{B}^\star=\mathcal{B}_{L_b},\qquad
\mathbf{X}^\star=\mathbf{X}_{L_b}.
\end{equation}

Physically, the beam basis \(\mathbf{v}_{m_1,m_2}^{\mathrm{ma}}(\hat{\mathbf{P}})\) in the MA codebook shares the same phase structure as the transmit array response vector \(\mathbf{a}_t(\theta_l,\varphi_l,\hat{\mathbf{P}})\). Their inner product mainly depends on whether the candidate beam direction is aligned with the channel path direction. When the directions are matched, the antenna positions have only a minor effect on this inner product. Therefore, the beam selection stage can be performed first based on the uniform phase assumption by \eqref{at_uniform}. After obtaining the selected beams, the MA positions \(\hat{\mathbf{P}}\) are then optimized with the beam selection fixed.

\subsection{Antenna Optimization With Fixed Beams}\label{subsec:antenna_optimization}
With the support set $\mathcal{B}^\star$, the precoding matrix can be further expressed as 
\begin{equation}
 \mathbf{W}(\hat{\mathbf P}, \mathcal{B}^\star, \mathcal{A})=  \bar{\boldsymbol{\Phi}}_{\mathcal{B}^\star}(\hat{\mathbf{P}})  {{{\bf{A}}}({\cal A})},
\end{equation}
in which the effective dictionary $\bar{\boldsymbol{\Phi}}_{\mathcal{B}^\star}(\hat{\mathbf{P}})$ is given by
\begin{equation}
 \bar{\boldsymbol{\Phi}}_{\mathcal{B}^\star}(\hat{\mathbf{P}})=
 \begin{bmatrix}
\boldsymbol{\Phi}_{\mathcal{B}^\star}(\hat{\mathbf{P}}) & \mathbf{0}\\
\mathbf{0} & \boldsymbol{\Phi}_{\mathcal{B}^\star}(\hat{\mathbf{P}})
\end{bmatrix}
\in \mathbb{C}^{N_T\times 2L_b},
\end{equation}
and the coefficient matrix is given by
\begin{equation}
 {{{\bf{A}}}({\cal A})}=   \left[ {\begin{array}{*{20}{c}}
{{{\bf{A}}_1}({\cal A})}\\
{{{\bf{A}}_2}({\cal A})}
\end{array}} \right]
\in \mathbb{C}^{2L_b \times \nu},
\end{equation}
where ${{\bf{A}}_1}$ and ${{\bf{A}}_2}$ are coefficient matrices for combining the common beam bases for each polarization. Specifically, the entries of ${{\bf{A}}}_1(\mathcal{A})$ and ${{\bf{A}}}_2(\mathcal{A})$ are exactly the combination weights $a_{s,i}^1$ and $a_{s,i}^2$ in \eqref{coeff}, respectively, i.e.,
\begin{equation}
[\mathbf{A}_1(\mathcal{A})]_{i+1,s} = a_{s,i}^1, \quad
[\mathbf{A}_2(\mathcal{A})]_{i+1,s} = a_{s,i}^2,
\end{equation}
for $i=0,1,\ldots,L_b-1$ and $s=1,2,\ldots,\nu$.  Substituting the precoding matrix into the received signal model, we obtain
\begin{equation}
\mathbf{y}
=
\mathbf{H}(\mathbf{P}) \bar{\boldsymbol{\Phi}}_{\mathcal{B}^\star}(\hat{\mathbf{P}}) \mathbf{A}(\mathcal{A}) \mathbf{x}
+
\mathbf{n}.
\end{equation}
This reveals that once the beam support set $\mathcal{B}^\star$ is fixed, the original high-dimensional transmit signal is projected onto the selected beam subspace. As a result, we can observe an equivalent reduced-dimension channel from the beam domain, where the transmit dimension is reduced from $N_T = 2N_1N_2$ to $2L_b$. Define the equivalent channel matrix as
\begin{equation}
\mathbf{H}_{\mathrm{eff}}(\hat{\mathbf{P}})
\triangleq
\mathbf{H}(\mathbf{P}) \bar{\boldsymbol{\Phi}}_{\mathcal{B}^\star}(\hat{\mathbf{P}})
\in \mathbb{C}^{N_R \times 2L_b}.
\end{equation}
According to the block-diagonal structure of $\mathbf{H}(\mathbf{P})$ in \eqref{eq:channel_field_response}, the equivalent channel can be explicitly expressed as
\begin{align}
&\mathbf{H}_{\mathrm{eff}}(\hat{\mathbf{P}})
=
\begin{bmatrix}
\mathbf{H}^{(1)}(\mathbf{P}) \boldsymbol{\Phi}_{\mathcal{B}^\star}(\hat{\mathbf{P}}) & \mathbf{0} \\
\mathbf{0} & \mathbf{H}^{(2)}(\mathbf{P}) \boldsymbol{\Phi}_{\mathcal{B}^\star}(\hat{\mathbf{P}})
\end{bmatrix}\\
& \quad =
\begin{bmatrix}
\mathbf{A}_R \boldsymbol{\Sigma}^{(1)} \mathbf{A}_T^{H}(\hat{\mathbf{P}}) \boldsymbol{\Phi}_{\mathcal{B}^\star}(\hat{\mathbf{P}}) & \mathbf{0} \\
\mathbf{0} & \mathbf{A}_R \boldsymbol{\Sigma}^{(2)} \mathbf{A}_T^{H}(\hat{\mathbf{P}}) \boldsymbol{\Phi}_{\mathcal{B}^\star}(\hat{\mathbf{P}})
\end{bmatrix}.\notag
\end{align}
Then the received signal can be rewritten as
\begin{equation}\label{efftrans}
\mathbf{y}
=
\mathbf{H}_{\mathrm{eff}}(\hat{\mathbf{P}}) \mathbf{A}(\mathcal{A}) \mathbf{x}
+
\mathbf{n}.
\end{equation}

\subsubsection{Low-complexity Objective}\label{lowobj}
To determine the optimal antenna positions, we aim to maximize the achievable rate of the equivalent channel under equal power allocation to the beams. Specifically, we define the energy normalization factor as
\begin{equation}
\gamma(\hat{\mathbf{P}}) = \mathrm{Tr}\left( \bar{\boldsymbol{\Phi}}_{\mathcal{B}^\star}(\hat{\mathbf{P}}) \bar{\boldsymbol{\Phi}}_{\mathcal{B}^\star}^H(\hat{\mathbf{P}}) \right).
\end{equation}
Then the achievable rate maximization problem is formulated as
\begin{equation}
\begin{aligned}
\max_{\hat{\mathbf{P}} \in \mathcal{P}} \quad
&
\log_2 \det\left(
\mathbf{I}_{2L_b}
+
\frac{P}{\sigma_n^2 \gamma(\hat{\mathbf{P}})}
\mathbf{H}_{\mathrm{eff}}^{H}(\hat{\mathbf{P}})
\mathbf{H}_{\mathrm{eff}}(\hat{\mathbf{P}})
\right),
\\[4pt]
\mathrm{s.t.} \quad
&
\gamma(\hat{\mathbf{P}})
=
\mathrm{Tr}\left(
\bar{\boldsymbol{\Phi}}_{\mathcal{B}^\star}(\hat{\mathbf{P}})
\bar{\boldsymbol{\Phi}}_{\mathcal{B}^\star}^H(\hat{\mathbf{P}})
\right).
\end{aligned}
\end{equation}
Due to the monotonicity of the $\log$ function, the optimization of the MA positions can be simplified to
\begin{equation}
\begin{aligned}
\mathrm{(P2)}:\;
\max_{\hat{\mathbf{P}} \in \mathcal{P}} \quad
&
\det\left(
\mathbf{I}_{2L_b}
+
\frac{P}{\sigma_n^2 \gamma(\hat{\mathbf{P}})}
\mathbf{H}_{\mathrm{eff}}^{H}(\hat{\mathbf{P}})
\mathbf{H}_{\mathrm{eff}}(\hat{\mathbf{P}})
\right),
\\[4pt]
\mathrm{s.t.} \quad
&
\gamma(\hat{\mathbf{P}})
=
\mathrm{Tr}\left(
\bar{\boldsymbol{\Phi}}_{\mathcal{B}^\star}(\hat{\mathbf{P}})
\bar{\boldsymbol{\Phi}}_{\mathcal{B}^\star}^H(\hat{\mathbf{P}})
\right),
\end{aligned}
\end{equation}
where \(L_b \in \{2,3,4\}\) in the 3GPP protocol, and thus \(2L_b\) is much smaller than the original transmit dimension \(2N_1N_2\). This significantly reduces the complexity of evaluating the objective function, and a local greedy search can be directly applied to $\mathrm{(P2)}$ for updating the antenna positions.
\subsubsection{Reducing Computational Overhead}\label{sec:computational_saving}

Based on the block-diagonal structure of the effective channel, the computations involving \(\hat{\mathbf{P}}\) can be rearranged to reduce the computational overhead during MA position optimization. Define
\begin{align}
\mathbf{C}_i&=\mathbf{A}_R\boldsymbol{\Sigma}^{(i)}\in \mathbb{C}^{(N_R/2) \times L},
\; i=1,2,\\
\mathbf{G}(\hat{\mathbf{P}})
&=
\mathbf{A}_T^{H}(\hat{\mathbf{P}})
\boldsymbol{\Phi}_{\mathcal{B}^\star}(\hat{\mathbf{P}})
\in \mathbb{C}^{L \times L_b}.
\end{align}
The effective channel matrix can be written as
\begin{equation}
\mathbf{H}_{\mathrm{eff}}(\hat{\mathbf{P}})
=
\begin{bmatrix}
\mathbf{C}_1 \mathbf{G}(\hat{\mathbf{P}}) & \mathbf{0} \\
\mathbf{0} & \mathbf{C}_2 \mathbf{G}(\hat{\mathbf{P}})
\end{bmatrix}.
\end{equation}
Let $\mathbf{D}_i
=
\mathbf{C}_i^{H}\mathbf{C}_i
\in \mathbb{C}^{L \times L}
$, $\eta(\hat{\mathbf{P}})
=
\frac{P}{\sigma_n^2 \gamma(\hat{\mathbf{P}})}$, and the covariance matrix can be expressed as
\begin{equation*}
\mathbf{H}_{\mathrm{eff}}^{H}(\hat{\mathbf{P}})
\mathbf{H}_{\mathrm{eff}}(\hat{\mathbf{P}})
=
\begin{bmatrix}
\mathbf{G}^{H}(\hat{\mathbf{P}})\mathbf{D}_1\mathbf{G}(\hat{\mathbf{P}}) &\!\!\! \mathbf{0} \\
\mathbf{0} &\!\!\!  \mathbf{G}^{H}(\hat{\mathbf{P}})\mathbf{D}_2\mathbf{G}(\hat{\mathbf{P}})
\end{bmatrix}.
\end{equation*}
Consequently, the determinant objective in \(\mathrm{(P2)}\) factorizes exactly into the product of
\(\det\left(
\mathbf{I}_{L_b}
+
\eta(\hat{\mathbf{P}})
\mathbf{G}^{H}(\hat{\mathbf{P}})
\mathbf{D}_1
\mathbf{G}(\hat{\mathbf{P}})
\right)\) and
\(\det\left(
\mathbf{I}_{L_b}
+
\eta(\hat{\mathbf{P}})
\mathbf{G}^{H}(\hat{\mathbf{P}})
\mathbf{D}_2
\mathbf{G}(\hat{\mathbf{P}})
\right)\). Therefore, \(\mathrm{(P2)}\) can be equivalently written as
\begin{equation}
\begin{aligned}
\mathrm{(\bar P2)}:\;\max_{\hat{\mathbf{P}} \in \mathcal{P}} \quad
&
\prod_{i=1}^{2}
\det\left(
\mathbf{I}_{L_b}
+
\eta(\hat{\mathbf{P}})
\mathbf{G}^{H}(\hat{\mathbf{P}})
\mathbf{D}_i
\mathbf{G}(\hat{\mathbf{P}})
\right),
\\
\mathrm{s.t.} \quad
&
\mathbf{G}(\hat{\mathbf{P}})
=
\mathbf{A}_T^{H}(\hat{\mathbf{P}})
\boldsymbol{\Phi}_{\mathcal{B}^\star}(\hat{\mathbf{P}}),
\\
&
\eta(\hat{\mathbf{P}})
=
\frac{P}{\sigma_n^2 \mathrm{Tr}\left(
\bar{\boldsymbol{\Phi}}_{\mathcal{B}^\star}(\hat{\mathbf{P}})
\bar{\boldsymbol{\Phi}}_{\mathcal{B}^\star}^H(\hat{\mathbf{P}})
\right)}.
\end{aligned}
\end{equation}

Since \(\mathbf{D}_i\) depends only on the receive array response and path gain matrices, which are independent of the MA positions \(\hat{\mathbf{P}}\), \(\mathbf{D}_1\) and \(\mathbf{D}_2\) can be precomputed and reused during position updates. For each candidate position \(\hat{\mathbf{P}}\), we compute $\mathbf{G}(\hat{\mathbf{P}})$ and then construct
\begin{equation}
\mathbf{M}_i(\hat{\mathbf{P}})
=
\mathbf{G}^{H}(\hat{\mathbf{P}})
\mathbf{D}_i
\mathbf{G}(\hat{\mathbf{P}})
\in \mathbb{C}^{L_b \times L_b},
\quad i=1,2,
\end{equation}
and evaluate the objective through
\begin{equation}
\log\det\left(
\mathbf{I}_{L_b}
+
\eta(\hat{\mathbf{P}})
\mathbf{M}_i(\hat{\mathbf{P}})
\right),
\quad i=1,2.
\end{equation}
This avoids constructing \(\mathbf{C}_i\) and the full \(\mathbf{H}_{\mathrm{eff}}(\hat{\mathbf{P}})\)  during MA position optimization, and also avoids directly computing the determinant of a \(2L_b \times 2L_b\) matrix. Instead, only two \(L_b \times L_b\) low-dimensional matrices need to be handled. Since \(L_b \in \{2,3,4\}\), the resulting computational cost is small and can be directly embedded into the local greedy search for updating the MA positions. \(\mathrm{(\bar P2)}\) is merely an equivalent rearrangement of \(\mathrm{(P2)}\), and thus does not change its optimal solution.

\subsubsection{Search for Different Indication Schemes}
\label{subsubsec:search_indication}

Since the objective in \(\mathrm{(\bar P2)}\) is inexpensive to evaluate and each antenna has only four feasible positions, i.e., $\left\{ \left( x_{n_1,n_2}^{i},y_{n_1,n_2}^{j}\right) \mid i,j\in \{1,2\}  \right\}$, the indication schemes can be handled with simple search strategies.

\begin{enumerate}
\item \textit{Bitmap Indicator:} We directly adopt a coordinate ascent search, i.e., the antennas are optimized one by one. For each antenna, all its feasible MA positions are enumerated while the positions of the remaining antennas are fixed, and the position yielding the best objective value is retained. The procedure is repeated over multiple rounds until a custom convergence criterion is met or a predefined maximum number of iterations is reached.

\item \textit{Cartesian Indicator:} The optimization variables are no longer the antenna positions themselves but the two position mapping vectors \(\mathbf{p}_x\) and \(\mathbf{p}_y\) in \eqref{posimap}. Since \(\mathbf{p}_x\) and \(\mathbf{p}_y\) determine the MA positions in a decoupled manner along the two Cartesian axes, we search over \(\mathbf{p}_x\) and \(\mathbf{p}_y\) in an alternating fashion. In each round, one vector is optimized while the other is fixed, and the procedure is repeated until convergence or until the maximum number of iterations is reached.

\item \textit{Partial Selection Indicator:} The positions of the \(N_m\) effective MA pairs must be determined before the search. We adopt a simple strategy: under the default configuration, the \(N_m\) MA pairs with the smallest energy are selected to change their positions. However, after optimization, some of these \(N_m\) MA pairs may still remain at their default positions, and thus the number of MA pairs that actually change positions may be smaller than \(N_m\). Consequently, the information carried by the partial selection indicator may be somewhat redundant.
\end{enumerate}


\subsection{Combination Coefficients}\label{subsec:combination_coefficients}
After the beam selection and antenna position optimization in the previous two subsections, the selected beam set and the MA position matrix are fixed as $\mathcal{B}^\star$ and $\hat{\mathbf{P}}^\star$, respectively. Accordingly, the effective dictionary and the effective channel are known as
\begin{equation}
\bar{\boldsymbol{\Phi}}_{\mathcal{B}^\star}(\hat{\mathbf{P}}^\star)
=
\begin{bmatrix}
\boldsymbol{\Phi}_{\mathcal{B}^\star}(\hat{\mathbf{P}}^\star) & \mathbf{0}\\
\mathbf{0} & \boldsymbol{\Phi}_{\mathcal{B}^\star}(\hat{\mathbf{P}}^\star)
\end{bmatrix}
\in\mathbb{C}^{N_T\times 2L_b}
\end{equation}
and
\begin{equation}
\mathbf{H}_{\mathrm{eff}}(\hat{\mathbf{P}}^\star)
=
\mathbf{H}(\hat{\mathbf{P}}^\star)
\bar{\boldsymbol{\Phi}}_{\mathcal{B}^\star}(\hat{\mathbf{P}}^\star)
\in\mathbb{C}^{N_R\times 2L_b}.
\end{equation}
Then the only remaining PMI variable is the combination coefficient set
\begin{equation}
\mathcal{A}=\{a_{s,i}^1,a_{s,i}^2\}_{s=1,i=0}^{\nu,L_b-1},
\end{equation}
which is equivalent to determining the matrix \(\mathbf{A}(\mathcal{A})\) in
\begin{equation}\label{efftrans_comb}
\mathbf{y}
=
\mathbf{H}_{\mathrm{eff}}(\hat{\mathbf{P}}^\star)
\mathbf{A}(\mathcal{A})\mathbf{x}
+
\mathbf{n}.
\end{equation}

To determine the combination coefficients, we perform the SVD on the effective channel \(\mathbf{H}_{\mathrm{eff}}(\hat{\mathbf{P}}^\star)\) rather than on the original channel \(\mathbf{H}(\hat{\mathbf{P}}^\star)\), since the precoding matrix is confined to the selected beam subspace. Let
\begin{equation}
\mathbf{H}_{\mathrm{eff}}(\hat{\mathbf{P}}^\star)
=
\mathbf{U}\boldsymbol{\Sigma}\mathbf{V}^{H},
\end{equation}
where \(\mathbf{U}\in\mathbb{C}^{N_R\times N_R}\) and \(\mathbf{V}\in\mathbb{C}^{2L_b\times 2L_b}\) are unitary matrices, and \(\boldsymbol{\Sigma}\in\mathbb{C}^{N_R\times 2L_b}\) is a diagonal matrix containing the singular values \(\{\lambda_1,\lambda_2,\ldots,\lambda_r\}\) in non-increasing order, with \(r=\mathrm{rank}(\mathbf{H}_{\mathrm{eff}}(\hat{\mathbf{P}}^\star))\). The unquantized optimal combination matrix is given by the first \(\nu\) columns of \(\mathbf{V}\), i.e.,
\begin{equation}
\mathbf{A}^{\mathrm{opt}}
=
\mathbf{V}(:,1:\nu),
\end{equation}
which aligns the precoding matrix with the \(\nu\) strongest eigenmodes of the effective channel. Note that the power allocation is not embedded in \(\mathbf{A}^{\mathrm{opt}}\). This is consistent with the 3GPP Type II codebook structure, where the UE reports only the beam combination coefficients, while the BS reconstructs the precoding matrix and determines the power allocation autonomously.

After obtaining \(\mathbf{A}^{\mathrm{opt}}\), we map it to the discrete codebook coefficients. Let \(\mathcal{Q}_1(\cdot)\) and \(\mathcal{Q}_2(\cdot)\) denote the quantizers for the two polarizations, respectively. The combination coefficients are then obtained as
\begin{equation}
a_{s,i}^1
=
\mathcal{Q}_1\left(
[\mathbf{A}^{\mathrm{opt}}]_{i+1,s}
\right),
\;
a_{s,i}^2
=
\mathcal{Q}_2\left(
[\mathbf{A}^{\mathrm{opt}}]_{L_b+i+1,s}
\right),
\end{equation}
for \(i=0,1,\ldots,L_b-1\) and \(s=1,2,\ldots,\nu\). The corresponding quantized matrices are
\begin{equation}
[\mathbf{A}_1]_{i+1,s}=a_{s,i}^1,
\;
[\mathbf{A}_2]_{i+1,s}=a_{s,i}^2,
\;
\mathbf{A}_q=
\begin{bmatrix}
\mathbf{A}_1\\
\mathbf{A}_2
\end{bmatrix}
\in\mathbb{C}^{2L_b\times \nu}.
\end{equation}
Finally, the precoding matrix with the quantized combination coefficients is
\begin{equation}
\mathbf{W}(\hat{\mathbf{P}}^\star,\mathcal{B}^\star,\mathcal{A})
=
\bar{\boldsymbol{\Phi}}_{\mathcal{B}^\star}(\hat{\mathbf{P}}^\star)
\mathbf{A}_q.
\end{equation}

It is worth noting that the power allocation is not part of the PMI feedback. It is used only to compute the achievable rate upper bound for performance comparison, with the optimal power allocation obtained via water-filling.

\section{Numerical Results}\label{sec_num}
We evaluate the proposed MA-oriented PMI codebook and the three-stage PMI computation procedure in this section. The BS is equipped with a DP-QPMA array with $N_1=N_2=8$, i.e., $N_1N_2=64$ dual-polarized MA pairs and $N_T=2N_1N_2=128$ transmit antennas, while the UE has $N_R=4$ fixed receive antennas arranged as two dual-polarized pairs. Each MA pair occupies a square aperture of side length $d_a\lambda$ and can be placed within a local square region of side length $d_s\lambda$ with $d_s=1$, so that its four feasible positions are separated by $\lambda/2$ along each Cartesian axis, as specified in \eqref{realp}. We set $L=6$ paths for the channel field response model. The codebook uses $O_1=O_2=4$ oversampling factors, yielding $N_1O_1 \times N_2O_2=4096$ candidate beams, from which $L_b=4$ common beams are selected for all layers, and the combination coefficients are quantized with $N_{\rm PSK}=8$ phase levels. We set the total transmit power to $P=1$ and compute the noise variance from the specified signal-to-noise ratio (SNR) as $\sigma_n^2=P/\mathrm{SNR}$. All results are averaged over $1000$ independent channel realizations. 

As a baseline, we evaluated the performance of the FPA in the same scenario by fixing all MA pairs at their default positions while retaining the same beam selection at the first stage. The FPA does not require optimizing the antenna positions and directly computes the combination coefficients at the default positions. In addition, for the upper bound benchmark, we remove the PMI codebook constraint and evaluate the maximum achievable rate under the optimized antenna configuration, thereby eliminating the limitations imposed by the codebook beam basis and the quantization loss. To obtain a tighter upper bound, we evaluate the maximum achievable rate over a subspace with the same dimension, i.e., the channel capacity of the first $2L_b$ eigenspaces. 
To alleviate the computational burden, we propose in Sec.~\ref{lowobj} to carry out the optimization using the objective function under equal power allocation. The simulation figures compare equal power allocation (EP) with optimal water-filling power allocation (WF).
 \begin{figure}[t]
\centering
\includegraphics[width=3.2in]{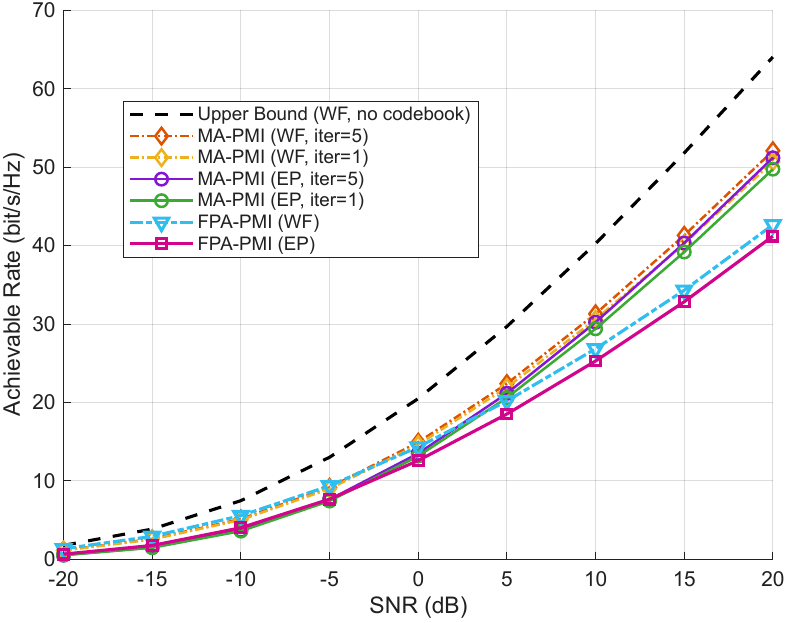}
\caption{Achievable rate comparison of the proposed MA-oriented PMI codebook with the baseline and the benchmark.}\label{fig_arc}
\vspace{-8pt}
\end{figure}

Fig.~\ref{fig_arc} shows the achievable rate of the proposed MA-oriented PMI codebook, the FPA-oriented legacy PMI codebook, and the upper bound without the codebook constraint, where the SNR ranges from $-20$ to $20$~dB in steps of $5$~dB. First, in the FDD system, when PMI feedback is employed, the MA system achieves a higher rate than the FPA system, and the performance gain becomes more pronounced as the SNR increases. Second, when the positions are optimized by the coordinate ascent method in Sec.~\ref{lowobj}, a single iteration already yields a substantial performance improvement, and the performance is close to that obtained after five iterations. Third, a noticeable gap still exists between the MA system in FDD and the upper bound, which arises because the codebook restricts the beam basis and because of the quantization loss in the combination coefficients. Finally, for the achievable rate of the MA system, the performance difference between water-filling power allocation and equal power allocation is small, and is smaller than that under the FPA system, indicating that using the achievable rate under equal power allocation as the optimization objective provides a good approximation to the original objective function.
 \begin{figure}[t]
\centering
\includegraphics[width=3.2in]{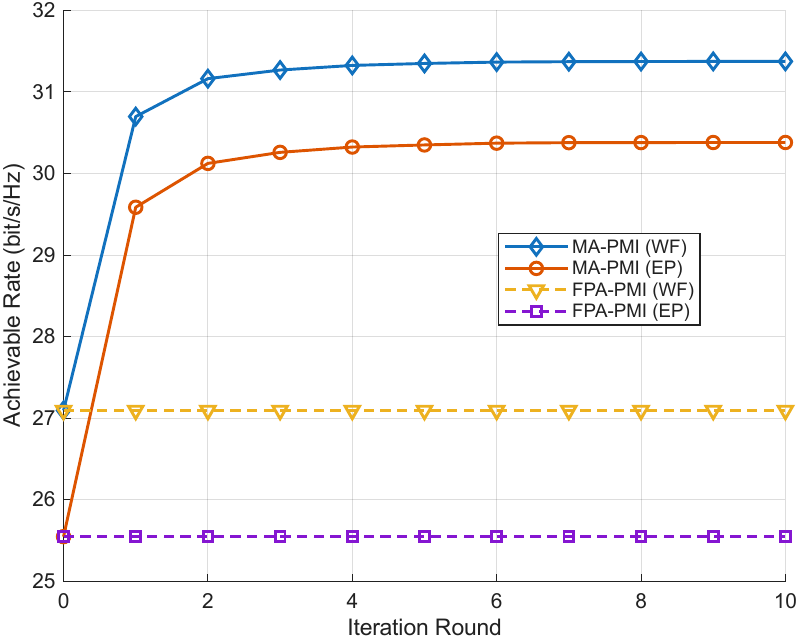}
\caption{Achievable rate improvement versus number of iterations for MA position optimization.}\label{fig_conv}
\vspace{-8pt}
\end{figure}

Fig.~\ref{fig_conv} shows the achievable rate improvement versus the number of iterations for MA position optimization. Specifically, we adopt the bitmap indicator scheme, in which all MA pairs are flexible and can be updated by the coordinate ascent algorithm. We fix the SNR at $10$~dB and run the coordinate ascent algorithm using the objective in \(\mathrm{(P2)}\). As can be seen from the results, before any position update, the MA system achieves the same performance as the FPA system, since the initial point of the MA position optimization is exactly the default configuration adopted by the FPA. After one iteration, a noticeable performance improvement is observed. After three iterations, the performance is already close to its maximum, and after five iterations, the performance gain becomes negligible. This rapid convergence indicates that the proposed MA system requires only a minimal number of iterations to reach a near-optimal state, making it highly suitable for real-time applications.

 \begin{figure}[t]
\centering
\includegraphics[width=3.2in]{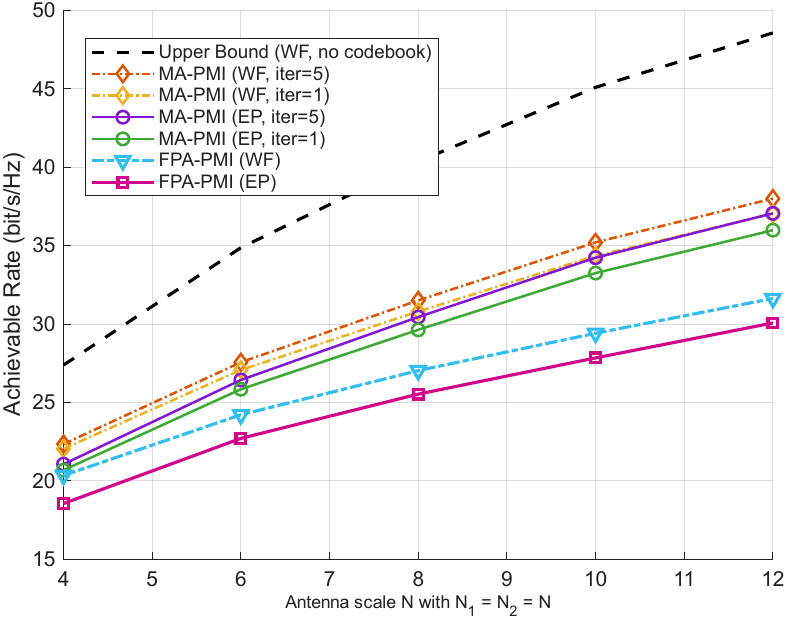}
\caption{Achievable rate versus number of transmit antennas.}\label{fig_ant}
\vspace{-8pt}
\end{figure}

Fig.~\ref{fig_ant} plots the achievable rate versus the number of transmit antennas at the BS, where we scale $N=N_1=N_2$ from $4$ to $12$. Since the number of transmit antennas in the DP-QPMA is $2N_1N_2$, we evaluate the number of transmit antennas ranging from $32$ to $288$. The transmit power is fixed, and the SNR is set to $10$~dB. Subject to the PMI feedback constraint, the codebook linearly combines at most $4$ beams, and at most $4$ data streams are transmitted. It can be observed that as the number of antennas increases, although the dimension of the exploited channel subspace remains unchanged, the achievable rate still increases with the number of antennas. This is because, in addition to the multiplexing gain, multiple antennas also provide a higher array gain. The gain diminishes as the number of antennas increases. Compared with the FPA system, the performance gain of the PMI-based beamforming in the MA system also increases with the number of antennas.
 \begin{figure}[t]
\centering
\includegraphics[width=3.2in]{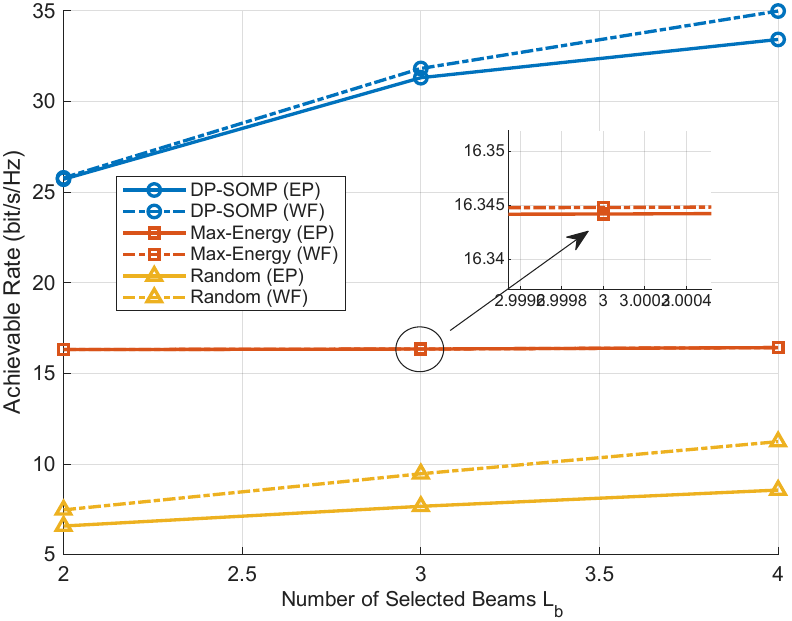}
\caption{Performance comparison of the proposed DP-SOMP beam selection algorithm with other strategies.}\label{fig_beam}
\vspace{-8pt}
\end{figure}

Fig.~\ref{fig_beam} depicts the achievable rate versus the number of selected beams, and we compare different beam selection strategies for the PMI codebook. In addition to the DP-SOMP algorithm proposed in Sec.~\ref{subsec:beam_selection}, we provide two other baselines, i.e., the maximum-energy criterion and random search. The former selects beams by comparing the sum energy under the dual-polarized channel and directly chooses the $L_b$ beams with the highest energy as the spatial basis. We evaluate the $L_b \in \{2,3,4\}$ cases supported in the standard under an SNR of $10$~dB. The proposed scheme outperforms the baselines, and its achievable rate increases with the number of selected beams. Under the maximum energy criterion, the performance gain of water-filling power allocation over equal power allocation is very small. This indicates that the equivalent channel constructed by the beams selected under this criterion has very close eigenvalues.

 \begin{figure}[t]
\centering
\includegraphics[width=3.2in]{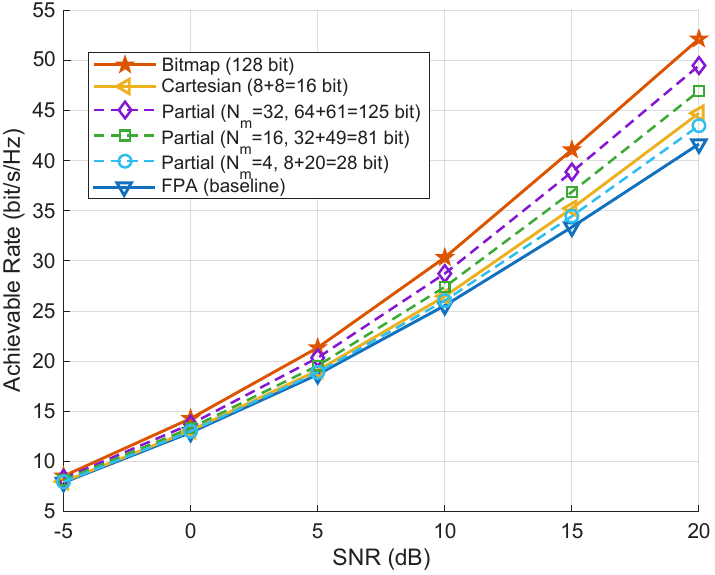}
\caption{Comparison of performance improvements and corresponding feedback overhead for different indicator schemes.}\label{fig_indicator}
\vspace{-8pt}
\end{figure}

Finally, Fig.~\ref{fig_indicator} evaluates the performance improvements and the corresponding feedback overhead for different indicator schemes. It is observed that the bitmap scheme achieves the highest achievable rate, while the other schemes suffer from varying degrees of performance loss. Since the partial selection indicator must report an additional combinatorial index, its feedback overhead reaches $125$ bits even when only half of the MA pairs are controlled, i.e., $N_m=32$, which is comparable to the $128$ bits of the bitmap scheme. The partial selection scheme still incurs a noticeable performance loss. For the Cartesian indicator, a feedback overhead of only $16$ bits yields a greater performance improvement than the partial selection indicator does with $28$ bits at $N_m=4$. This suggests that the bitmap indicator is preferable when a high feedback overhead is affordable, the partial selection indicator is preferable in moderate-feedback scenarios, and the Cartesian indicator is preferable in low-feedback scenarios.

\section{Conclusion}\label{sec_conclude}

This paper developed an MA-oriented PMI codebook for FDD MIMO systems from a standardization perspective. The DP-QPMA architecture enabled discrete antenna positioning, while the proposed beam bases incorporated position parameters and coupled horizontal and vertical phase responses. Three position indicators offered different trade-offs between positioning flexibility and feedback overhead. A three-stage procedure combined DP-SOMP beam selection, antenna position refinement, and coefficient optimization over an equivalent channel. The position search used two small determinants to reduce computational overhead during antenna position optimization. Simulations demonstrated rate gains over the FPA baseline with few position updates and showed how the indication schemes accommodated different feedback budgets.

These results suggest that low-overhead position indication can support MA deployment while retaining the beam selection and coefficient combination structure of existing PMI codebooks. This provides a basis for extending standardized codebooks to reconfigurable arrays. Future work should examine position indicator configuration, signaling integration, and robustness to channel estimation errors and movement delays.

\bibliographystyle{IEEEtran}
\bibliography{IEEEabrv, mybib}

\end{document}